\documentclass[nofootinbib,aps,a4paper,letterpaper,superscriptaddress,
twocolumn,showpacs,times,eqsecnum]{revtex4}
\usepackage{amsmath}
\usepackage{amsfonts}
\usepackage{booktabs}
\usepackage{multirow}
\usepackage{siunitx}
\usepackage{adjustbox}
\pdfoutput=1
\usepackage{graphicx}
\usepackage{color}
\usepackage{braket}
\usepackage{dcolumn}
\usepackage{bm,url}
\usepackage[linktocpage]{hyperref}
\usepackage{subfigure}
\usepackage{amsfonts}
\usepackage[usenames,dvipsnames,svgnames]{xcolor}  %% colored text
\usepackage{hyperref}
\definecolor{oxfordblue}{rgb}{0.0, 0.13, 0.28}
\definecolor{burgundy}{rgb}{0.5, 0.0, 0.13}
\definecolor{darkolivegreen}{rgb}{0.33, 0.42, 0.18}
\definecolor{darkblue}{rgb}{0,0,0.5}
\definecolor{richcarmine}{rgb}{0.84, 0.0, 0.25}
\definecolor{darkblue}{rgb}{0,0,0.5}
\definecolor{bluer}{rgb}{0.00,0.50,0.75}{}
\hypersetup{colorlinks=true, citecolor=red, linkcolor=blue,
 urlcolor = magenta, filecolor=magenta}

\begin{document}

 \newcommand\be{\begin{equation}}
  \newcommand\ee{\end{equation}}
 \newcommand\bea{\begin{eqnarray}}
  \newcommand\eea{\end{eqnarray}}
 \newcommand\bseq{\begin{subequations}} %solo con amsmath
  \newcommand\eseq{\end{subequations}}
 \newcommand\bcas{\begin{cases}}
  \newcommand\ecas{\end{cases}}
 \newcommand{\p}{\partial}
 \newcommand{\f}{\frac}

 \title{From dark-matter-deficient galaxies toward baryon-consistent clusters:
a unified virial analysis of modified gravity}

 \author{S. Shamari}
 \email{shahryar@hafez.shirazu.ac.ir}

 \affiliation{Department of Physics, College of
Science, Shiraz University, Shiraz 71454, Iran}
 \affiliation{Biruni Observatory, College of Science, Shiraz University, Shiraz
71454, Iran}

 \author{A. Sheykhi}
 \email{asheykhi@shirazu.ac.ir}

 \affiliation{Department of Physics, College of
Science, Shiraz University, Shiraz 71454, Iran}
 \affiliation{Biruni Observatory, College of Science, Shiraz University, Shiraz
71454, Iran}

 \author{Emmanuel N. Saridakis}
 \email{msaridak@noa.gr}
 \affiliation{Institute for Astronomy, Astrophysics, Space Applications and
Remote Sensing, National Observatory of Athens, 15236 Penteli, Greece}
 \affiliation{Departamento de Matem\'{a}ticas, Universidad Cat\'{o}lica del
  Norte, Avda. Angamos 0610, Casilla 1280, Antofagasta, Chile}
 \affiliation{CAS Key Laboratory for Research in Galaxies and Cosmology,
School
  of Astronomy and Space Science,
  University of Science and Technology of China, Hefei 230026, China}

\begin{abstract}

Dark-matter-deficient galaxies provide useful tests of the ability of modified
gravity to account for different dynamical mass discrepancies across astrophysical
scales.
We construct a generalized virial framework and we apply
it to Modified Newtonian Dynamics (MOND), Moffat's
modified gravity (MOG), nonlocal gravity, and
nonextensive gravity, treating MOND at the field
level and the remaining models through their pairwise force laws. We use  five
dark-matter-deficient galaxy candidates, and we find that the profile-weighted
virial corrections range from $3.9$ to $7.4$ in isolated MOND, from $0.30$ to $0.65$
in nonlocal gravity, and from $0.008$ to $0.036$ in MOG with universal parameters.
This different behavior arises from the acceleration dependence of MOND and the
characteristic interaction length scales of MOG and nonlocal gravity. Moreover, for
the intracluster-gas profile of Abell 2029, the corresponding corrections are
$2.17$-$2.63$, $10.92$, and $8.84$, respectively, compared with a profile-weighted
hydrostatic discrepancy of $7.02$. Our results demonstrate how simultaneous galaxy-
and cluster-scale investigations can constrain the form and universality of
gravitational modifications, and thus motivating further investigations into the
conditions under which galaxy clusters could be dynamically consistent with their
baryonic content.

\end{abstract}


\maketitle
\section{Introduction}

Galaxy and cluster dynamics alongside the large scale structure have been associated
with dark
matter
\cite{Zwicky1933,Oort1932,Rubin1970,Rubin1978,Rubin1980,Persic1996,Blumenthal1984,
Kravtsov2012,Blandford1991,Roupas:2013xga}. Since galaxies need potential  wells to
form,   within $\Lambda$CDM paradigm dark matter provides these wells in a sufficient
way,
and such relation between halo mass and stellar mass has been confirmed
observationally and by simulations
\cite{White1978,Mandelbaum2006,Behroozi2010,Moster2010}. Nevertheless, its
particle nature is still unknown.  LUX-ZEPLIN and
XENONnT projects that detect these particles directly just constrained several
candidates without establishing their
existence \cite{XENONnT2025,LZ2025}. On the other hand, cold dark matter faces
significant challenges including the core-cusp,
missing-satellites and too-big-to-fail problems
\cite{Navarro1997,Springel2008,deBlok2010,Oh2015,Read2017,Klypin1999,Moore1999,
BoylanKolchin2011}. The proposed baryonic feedback may reduce some of these tensions
\cite{Pontzen2012,BenitezLlambay2019} while there are further motivations to test
models of structure formation such as the asymmetry of the
Andromeda satellite system \cite{Kanehisa2025}.

In this work we are interested   in  considering systems whose  dynamics is in
agreement with their baryonic mass, and then we probe the necessary gravitational
interaction. The first systems expected to contain little or no dark matter were
tidal dwarfs
\cite{Bournaud2007,Gentile2007,Lelli2015}. But the discovery of NGC 1052-DF2 and
the latter identification of DF4 was a turning point because these ultra-diffuse
galaxies were not easily associated with a tidal
origin \cite{vanDokkum2018,vanDokkum2019}. Notably, the  half-light dynamical mass
  derived for DF2 is comparable to the enclosed stellar mass
\cite{Danieli:2019zyi}. Since then, more examples have been observed, including
H\,{\sc i}-selected dwarf candidates \cite{Guo2020}, H\,{\sc i}-rich
ultra-diffuse galaxies with rotation curves consistent with their baryonic potentials
 \cite{ManceraPina2019} and spirals with
dynamical masses close to their baryonic mass \cite{Chen2024}. In this context, FCC
224, that is
located in the Fornax outskirts, was identified as a candidate. Subsequent KCWI
observations supported a low dynamical mass within its stellar extent
\cite{Romanowsky2024,Buzzo2025}. Similarities with DF2 and DF4 have also been
discussed to define a new class \cite{Buzzo2025,Tang2025}. In addition, DF9 and FCC
240 have been identified as further candidates \cite{Keim:2026ogd,Buzzo2026}. We
should point out that
the tracer, aperture, and baryonic components included are significant in the
reported mass ratios. Therefore, consistency
between dynamical and stellar masses within a measured region does not establish
the absence of dark matter throughout a galaxy's outer halo.

A meaningful comparison of modified gravity theories
\cite{CANTATA:2021asi,Nojiri:2003ft,Capozziello:2011et,Clifton:2011jh,Cai:2015emx,
Nojiri:2017ncd,Chen:2019ftv,Wang:2023qfm} requires relating the observed
mass discrepancy to the virial balance using consistent matter profiles, integration
regions, and dynamical and boundary assumptions
\cite{Khalifeh:2019idu,Schmidt:2010jr,Dantas2026}.
Virial relations have previously been developed in
MOND \cite{Milgrom:2013fva} and nonlocal gravity
\cite{Mashhoon2016}, while Moffat's modified gravity
(MOG) has been investigated at cluster scales
using X-ray observations
\cite{Moffat:2013uaa,Brownstein2007,Israel2016,Nieuwenhuizen2018}.

In the present
work, we develop a unified virial framework for particle and continuous systems,
introducing an effective virial discrepancy that quantifies the gravitational
correction to the Newtonian virial balance. We apply this framework to MOND, MOG,
nonlocal gravity, and nonextensive gravity, investigating their behavior across
astrophysical scales. Since MOND involves nonlinear field equations, we evaluate its
virial contribution directly from the acceleration field, while treating the
remaining models through their pairwise force corrections.

We then calculate profile-weighted corrections for DF2,
DF4, DF9, FCC 224, and FCC 240 using deprojected stellar
profiles and stated parameter prescriptions. At cluster
scales, we examine the X-COP gas profile of Abell 2029
within $R_{500}$, investigating the sensitivity of the
virial corrections to the adopted aperture, density profile,
and model parameters. Through these applications, we
investigate how different gravitational modifications
respond to changes in the acceleration regime and the
spatial extent of astrophysical systems, and identify
the requirements for matched observational comparisons.

The paper is organized as follows. Section~\ref{virialframework} develops the
virial framework, and Sec.~\ref{virialmodifiedgravity} derives the corrections
for the four gravity models. Section~\ref{Applications} presents the galaxy
comparisons and the Abell 2029 calculation, including robustness checks and
literature context. Finally, Sec.~\ref{Conclusions} summarizes the results and
their implications.

\section{Generalized virial framework}
\label{virialframework}

We first derive the virial identity for a system of particles interacting through a
modified central pair force. Then we define an effective virial discrepancy relative
to
the Newtonian contribution. This formulation applies to models that have a symmetric
pairwise description.

For an isolated system of particles with fixed masses, the internal force is
described by a central pairwise interaction
\begin{equation}
    \mathbf{F}_{ij}
    =
    -\frac{Gm_i m_j}{r_{ij}^{2}}
    \left(1+\mathcal{Q}_{ij}\right)
    \hat{\mathbf{r}}_{ij},
    \label{eq:general_force}
\end{equation}
where $r_{ij}=|\mathbf{r}_i-\mathbf{r}_j|$ and
$\hat{\mathbf{r}}_{ij}=(\mathbf{r}_i-\mathbf{r}_j)/r_{ij}$. The dimensionless
function
$\mathcal{Q}_{ij}$ describes the departure from Newtonian gravity. We assume that
$\mathcal{Q}_{ij}=\mathcal{Q}_{ji}$ and that it vanishes in the Newtonian limit.
This description covers the pairwise models considered below.  MOND has
nonlinear field equations, so it is treated separately at the field level.

In the centre-of-mass frame we define the moment-of-inertia and kinetic energy as
\begin{equation}
    I=\frac{1}{2}\sum_i m_i r_i^2,
    \qquad
    K=\frac{1}{2}\sum_i m_i v_i^2.
    \label{eq:inertia_kinetic}
\end{equation}
The equations of motion give the exact identity
\begin{equation}
    \ddot I
    =2K+\sum_i \mathbf{r}_i\cdot\mathbf{F}_i
    =2K-\sum_{i<j}\frac{Gm_i m_j}{r_{ij}}
       \left(1+\mathcal{Q}_{ij}\right).
    \label{eq:virial_identity_start}
\end{equation}
We separate the Newtonian potential energy,
\begin{equation}
    U_{\mathrm N}
    =-\sum_{i<j}\frac{Gm_i m_j}{r_{ij}},
    \label{eq:newtonian_potential}
\end{equation}
from the virial correction due to the modified force,
\begin{equation}
    D_{\mathcal G}
    =-\sum_{i<j}\frac{Gm_i m_j}{r_{ij}}\mathcal{Q}_{ij}.
    \label{eq:virial_correction}
\end{equation}
Thus, the moment-of-inertia identity becomes
\begin{equation}
    \ddot I=2K+U_{\mathrm N}+D_{\mathcal G}.
    \label{eq:exact_virial_identity}
\end{equation}
For a bounded system in a statistically stationary state, the long-time average of
$\ddot I$ vanishes. The generalized virial theorem is therefore
\begin{equation}
    2\langle K\rangle
    =-\langle U_{\mathrm N}\rangle-\langle D_{\mathcal G}\rangle.
    \label{eq:generalized_virial}
\end{equation}

We express the correction relative to a Newtonian virial
analysis. The shape, velocity distribution and the integration region are held fixed,
and only the normalization of the mass profile
is varied.  $M$ is the baryonic mass and $M_{\rm dyn}$ the corresponding
Newtonian-equivalent virial mass. For a complete isolated
system in statistical equilibrium we define
\begin{equation}
    1+f_{\mathrm{eff}}
    \equiv \frac{M_{\mathrm{dyn}}}{M}
    \equiv \frac{2\langle K\rangle}{-\langle U_{\mathrm N}\rangle}.
    \label{eq:effective_virial_fraction}
\end{equation}
Combining this definition with Eq.~\eqref{eq:generalized_virial} yields
\begin{equation}
    f_{\mathrm{eff}}
    =\frac{\langle D_{\mathcal G}\rangle}
           {\langle U_{\mathrm N}\rangle},
    \qquad
    \frac{M_{\mathrm{dyn}}}{M}
    =1+\frac{\langle D_{\mathcal G}\rangle}
             {\langle U_{\mathrm N}\rangle}.
    \label{eq:effective_mass_ratio}
\end{equation}
Accordingly, $f_{\mathrm{eff}}$ quantifies the virial mass discrepancy for the
adopted profile and integration region. Under a Newtonian interpretation, the
entire discrepancy may be attributed to an additional mass component. In modified
gravity, however, $f_{\mathrm{eff}}$ measures the change in the virial balance and
does not by itself identify the physical origin of the discrepancy.

We proceed by extending the calculation to continuous matter distributions and we
specify the profile integrals used
in the applications.
Let $\mathcal{V}$ denote the integration volume and let
$\rho(\boldsymbol{x})$ be the baryonic mass density within it. The enclosed
baryonic mass is
\begin{equation}
    M_{\mathcal{V}}
    =\int_{\mathcal{V}}\rho(\boldsymbol{x})\,{\rm d}^{3}x.
    \label{eq:continuous_mass}
\end{equation}
For a model that admits a symmetric pairwise correction kernel
$\mathcal{Q}(\boldsymbol{x},\boldsymbol{x}')$, with
$s=|\boldsymbol{x}-\boldsymbol{x}'|$, the Newtonian contribution and the
modified-gravity virial correction are
\begin{align}
    U_{\rm N}
    &=-\frac{G}{2}
    \int_{\mathcal{V}}{\rm d}^{3}x
    \int_{\mathcal{V}}{\rm d}^{3}x'\,
    \frac{\rho(\boldsymbol{x})\rho(\boldsymbol{x}')}{s},
    \label{eq:UN_continuous}\\
    D_{\mathcal G}
    &=-\frac{G}{2}
    \int_{\mathcal{V}}{\rm d}^{3}x
    \int_{\mathcal{V}}{\rm d}^{3}x'\,
    \frac{\rho(\boldsymbol{x})\rho(\boldsymbol{x}')}{s}
    \mathcal{Q}(\boldsymbol{x},\boldsymbol{x}').
    \label{eq:DG_continuous}
\end{align}
The factor of $1/2$ avoids double-counting pairs. The continuous moment of inertia
and kinetic energy are
\begin{equation}
    I=\frac{1}{2}\int_{\mathcal{V}}\rho(\boldsymbol{x})x^{2}\,{\rm d}^{3}x,
    \qquad
    K=\frac{1}{2}\int_{\mathcal{V}}\rho(\boldsymbol{x})
    v^{2}(\boldsymbol{x})\,{\rm d}^{3}x.
    \label{eq:continuous_inertia_kinetic}
\end{equation}
Here, $v^2(\mathbf{x})$ denotes the local mean squared
particle velocity, including random motions.
For a gaseous system, the corresponding kinetic
contribution includes thermal motions.
For a complete, isolated system, replacing the particle sums by these integrals
gives the virial identity
\begin{equation}
    \ddot I=2K+U_{\rm N}+D_{\mathcal G}.
    \label{eq:continuous_virial_identity}
\end{equation}
Now, for a finite observational aperture, the virial balance
can also contain surface, mass-flux, exterior-mass,
and external-tidal contributions. We denote their net contribution, with its sign
defined by the following equation, by $\mathcal{B}_{\mathcal V}$, namely
\begin{equation}
    \ddot I=2K+U_{\rm N}+D_{\mathcal G}+\mathcal{B}_{\mathcal V}.
    \label{eq:continuous_virial_with_boundary}
\end{equation}
Consequently, for a statistically stationary system,
the complete Newtonian-equivalent virial mass discrepancy
within the aperture becomes
\begin{equation}
\frac{M_{\rm dyn}}{M_V}-1
=
\frac{\langle D_G\rangle+\langle B_V\rangle}
{\langle U_N\rangle}.
    \label{eq:effective_mass_ratio_with_boundary}
\end{equation}
Throughout the following analysis, we retain the definition
$f_{\rm eff}\equiv\langle D_G\rangle/\langle U_N\rangle$
for the gravitational contribution to the virial
discrepancy. Its identification with the complete
Newtonian-equivalent mass discrepancy requires the
boundary and external contributions to be negligible.

For a spherical density profile $\rho(r)$ truncated at radius $R$, define
\begin{equation}
    M(<r)=4\pi\int_{0}^{r}\rho(\tilde r)\tilde r^{2}\,{\rm d}\tilde r.
\end{equation}
The Newtonian contribution then reduces to
\begin{equation}
    U_{\rm N}
    =-4\pi G\int_{0}^{R}\rho(r)M(<r)r\,{\rm d}r.
    \label{eq:UN_spherical}
\end{equation}
If the correction depends only on pair separation,
$\mathcal{Q}=\mathcal{Q}(s;\boldsymbol{\theta})$, where
$\boldsymbol{\theta}$ denotes the model parameters, the angular integrations in
Eq.~\eqref{eq:DG_continuous} give
\begin{equation}
  D_{\mathcal G}
    =-8\pi^{2}G
    \int_{0}^{R}{\rm d}r\int_{0}^{R}{\rm d}r'\,
    r^{2}r'^{2}\rho(r)\rho(r')
    \overline{\mathcal{Q}}(r,r';\boldsymbol{\theta}),
    \label{eq:DG_spherical}\end{equation}
   \begin{equation}
   \overline{\mathcal{Q}}(r,r';\boldsymbol{\theta})
    =\frac{1}{2}\int_{-1}^{1}
    \frac{\mathcal{Q}\!\left(
    \sqrt{r^{2}+r'^{2}-2rr'\mu};\boldsymbol{\theta}\right)}
    {\sqrt{r^{2}+r'^{2}-2rr'\mu}}\,{\rm d}\mu.
    \label{eq:Q_angular_average}
\end{equation}
For nonspherical systems or kernels that depend separately on the two positions,
the full integrals in Eqs.~\eqref{eq:UN_continuous} and
\eqref{eq:DG_continuous} must be evaluated.

Thus, each pairwise calculation requires a specified density profile, aperture, and
parameter set, with $U_{\rm N}$ and $D_{\mathcal G}$ evaluated over the same volume.
For models that do not admit a symmetric pairwise representation, including MOND,
the virial correction must instead be obtained directly from the gravitational
field. In either case, interpreting the result as a complete virial comparison
also requires that the relevant boundary and external contributions be negligible
or explicitly included.

\section{Virial corrections in modified-gravity models}
\label{virialmodifiedgravity}

We now derive the virial corrections for four modified-gravity models. MOND requires
a field-level treatment because its field equations are nonlinear, whereas MOG,
nonlocal gravity, and nonextensive gravity admit the pairwise description introduced
in Sec.~\ref{virialframework}. The resulting corrections depend on the acceleration
profile or on the distribution of pair separations relative to the characteristic
scales of each model.

Modified Newtonian Dynamics (MOND) introduces the acceleration scale $a_{0}$
\cite{Milgrom:1983ca,
McGaugh:2016leg,Lelli:2016cui,Rodrigues:2018duc,
Li2021,Chan2022,Julio2025,Ciocan2026}. For an isolated, spherically symmetric system,
the
magnitudes of the MOND and Newtonian accelerations satisfy
\begin{equation}
    g_{\rm N}
    =g_{\rm M}\,
    \mu\!\left(\frac{g_{\rm M}}{a_{0}}\right),
    \qquad
    g_{\rm M}
    =g_{\rm N}\,
    \nu\!\left(\frac{g_{\rm N}}{a_{0}}\right),
    \label{eq:mond_mu_nu_relations}
\end{equation}
where $\mu$ and $\nu$ are the corresponding interpolation functions. They recover
the Newtonian regime at high acceleration, while in the deep-MOND limit
$\nu(y)\simeq y^{-1/2}$. For a spherical baryonic profile,
$g_{\rm N}(r)=GM(<r)/r^{2}$. Since both acceleration vectors point inward, the
MOND contribution to the virial balance is
\begin{equation}
\begin{aligned}
    D_{\rm MOND}
    &=\int_{\mathcal{V}}\rho(\boldsymbol{x})\,
    \boldsymbol{x}\mathbin{\cdot}
    \left[\boldsymbol{g}_{\rm M}(\boldsymbol{x})
    -\boldsymbol{g}_{\rm N}(\boldsymbol{x})\right]
    {\rm d}^{3}x\\
    &=-4\pi\int_{0}^{R}\rho(r)r^{3}g_{\rm N}(r)
    \left[
    \nu\!\left(\frac{g_{\rm N}(r)}{a_{0}}\right)-1
    \right]{\rm d}r .
\end{aligned}
\label{eq:mond_virial_correction}
\end{equation}
Therefore, the correction is determined by the full acceleration profile within
the adopted region. It is suppressed when the profile lies predominantly in the
Newtonian regime and becomes nonzero when a significant part of the system probes
the low-acceleration regime.

Equation \eqref{eq:mond_virial_correction} assumes an isolated spherical system.
In non-isolated systems, the external-field effect can
modify the internal MOND acceleration and consequently
its virial contribution \cite{Kelleher2024}.
This may be particularly relevant to galaxies embedded
in group or cluster environments.

We next consider Moffat's modified gravity (MOG), whose weak-field force between
two point masses is \cite{Moffat2006,Moffat2013}
\begin{equation}
    \boldsymbol{F}_{ij}^{\rm MOG}
    =-\frac{G_{\rm N}m_i m_j}{r_{ij}^{2}}
    \left[
    1+\alpha-\alpha(1+\mu r_{ij})e^{-\mu r_{ij}}
    \right]\hat{\boldsymbol{r}}_{ij}.
    \label{eq:mog_force}
\end{equation}
Here, $\alpha$ sets the strength of the modification and $\mu^{-1}$ its
characteristic range. The corresponding dimensionless correction kernel is
\begin{equation}
    \mathcal{Q}_{\rm MOG}(s)
    =\alpha\left[1-(1+\mu s)e^{-\mu s}\right],
    \label{eq:mog_Q}
\end{equation}
and the virial correction for a continuous density profile follows from
Eq.~\eqref{eq:DG_continuous}, i.e.
\begin{equation}
    D_{\rm MOG}
    =-\frac{G_{\rm N}}{2}
    \int_{\mathcal{V}}{\rm d}^{3}x
    \int_{\mathcal{V}}{\rm d}^{3}x'\,
    \frac{\rho(\boldsymbol{x})\rho(\boldsymbol{x}')}{s}
    \mathcal{Q}_{\rm MOG}(s),
       \label{eq:mog_virial_correction}
\end{equation}
with  $
    s=|\boldsymbol{x}-\boldsymbol{x}'|$.
For separations much smaller than the MOG range,
\begin{equation}
    \mathcal{Q}_{\rm MOG}(s)
    \simeq \frac{\alpha\mu^{2}s^{2}}{2},
    \qquad \mu s\ll1,
    \label{eq:mog_short_distance}
\end{equation}
so the correction is suppressed. At large separations,
\begin{equation}
    \mathcal{Q}_{\rm MOG}(s)\longrightarrow\alpha,
    \qquad \mu s\gg1,
    \label{eq:mog_long_distance}
\end{equation}
and therefore $D_{\rm MOG}\simeq\alpha U_{\rm N}$ when most of the virial-weighted
pair distribution lies in this regime. Thus, the MOG correction depends on both
the system's pair-separation distribution and the adopted prescriptions for
$\alpha$ and $\mu$ \cite{Negrelli2018,DeMartino2017}.

 On the other hand, in nonlocal gravity (NLG), the Newtonian force is modified by a
distance-dependent kernel \cite{Hehl2009,Chicone2012,Mashhoon2011,Rahvar2014}. For
two point masses
separated by $r_{ij}$, we write
\begin{equation}
    \boldsymbol{F}_{ij}
    =-\frac{Gm_i m_j}{r_{ij}^{2}}
    \left[1+\mathcal{N}(r_{ij})\right]
    \hat{\boldsymbol{r}}_{ij},
    \label{eq:nlg_force}
\end{equation}
where
\begin{equation}
    \mathcal{N}(r)
    =\alpha_{0}\left[
    1-\left(1+\frac{\mu_{0}r}{2}\right)e^{-\mu_{0}r}
    \right]-\mathcal{E}(r).
    \label{eq:nlg_kernel}
\end{equation}
Here, $\alpha_{0}$ sets the asymptotic amplitude, $\mu_{0}^{-1}$ is the
characteristic range, and $\mathcal{E}(r)$ denotes an additional short-range
term (in the following we set $\mathcal{E}(r)=0$). For an
extended
system, the corresponding virial correction follows from
Eq.~\eqref{eq:DG_continuous} with
$\mathcal{Q}(\boldsymbol{x},\boldsymbol{x}')=\mathcal{N}(s)$, where
$s=|\boldsymbol{x}-\boldsymbol{x}'|$. The effective discrepancy is then
$f_{\rm eff}=\langle D_{\rm NLG}\rangle/\langle U_{\rm N}\rangle$.

Spiral-galaxy rotation-curve fits give
$\alpha_{0}=10.94\pm2.56$ and
$\mu_{0}=0.059\pm0.028\,{\rm kpc}^{-1}$ \cite{Rahvar2014}. These central values
correspond to
\begin{equation}
    \lambda_{0}\equiv\frac{2}{\alpha_{0}\mu_{0}}
    \simeq 3\,{\rm kpc},
    \qquad
    \mu_{0}^{-1}\simeq17\,{\rm kpc}.
    \label{eq:nlg_scales}
\end{equation}
At $r\gg\mu_{0}^{-1}$, the kernel approaches
$\mathcal{N}(r)\simeq\alpha_{0}$. Thus, if the virial-weighted pair distribution
lies mainly in this regime, $f_{\rm eff}\simeq\alpha_{0}$, with a reduction
determined by the fraction of pairs at smaller separations. At
$r\ll\mu_{0}^{-1}$, instead,
$\mathcal{N}(r)\simeq r/\lambda_{0}$. Therefore, for a compact system with
maximum pair separation $D_{0}\ll\mu_{0}^{-1}$ and $\alpha_{0}>0$,
\begin{equation}
    f_{\rm eff}
    \lesssim \frac{D_{0}}{\lambda_{0}},
    \label{eq:nlg_compact_bound}
\end{equation}
with a tighter estimate obtained by replacing $D_{0}$ with a characteristic
virial-weighted separation. Consequently, the same parameter choice can yield a
small correction in compact systems and a substantially larger one in systems
sampling separations beyond the characteristic range.

Motivated by the thermodynamic formulation of gravity
and its generalizations
\cite{Bardeen1973,Bekenstein1973,Hawking1975,Jacobson1995,Padmanabhan2002,
Padmanabhan2005,Ver}, we also
consider
nonextensive gravity, in which the force law depends
on the Tsallis parameter $\delta$
\cite{Tsallis1988,TsallisCirto2013,Sheykhi2020,Shamari2026}. We write
\begin{equation}
    \boldsymbol{F}_{ij}
    =-\frac{Gm_i m_j}{r_{ij}^{2}}
    \left[1+\mathcal{N}_{\delta}(r_{ij})\right]
    \hat{\boldsymbol{r}}_{ij},
    \label{eq:nonextensive_force}
\end{equation}
with
\begin{equation}
    \mathcal{N}_{\delta}(r)
    =\frac{2\delta-1}{2-\delta}
    \left(\frac{\ell_{0}}{r}\right)^{2\delta-2}-1.
    \label{eq:nonextensive_kernel}
\end{equation}
The length $\ell_{0}$ makes the force law dimensionally consistent. For the
attractive branch considered here, $1/2<\delta<2$. Substituting
$\mathcal{Q}=\mathcal{N}_{\delta}(s)$ in Eq.~\eqref{eq:DG_continuous} gives
$D_{\delta}$, and the corresponding discrepancy is
$f_{\rm eff}=\langle D_{\delta}\rangle/\langle U_{\rm N}\rangle$.

\begin{table*}[t]
\caption{Observed half-light dynamical and stellar masses for the
selected galaxies within the three-dimensional half-light radius
$r_{1/2}$. The final column gives
$f_{\star}^{\rm obs}=M_{\rm dyn}/M_{\star}-1$.
The ranges marked by $^{a}$ are arithmetic envelopes obtained
from separate mass endpoints, not joint confidence or credible
intervals. For FCC 224 and FCC 240, the mass ratios and their
$1\sigma$ intervals are taken directly from the source.
Stellar masses marked by $^{b}$ are estimated as half the
reported total stellar masses, assuming that stellar mass
follows the light.}
\label{tab:galaxy_mass_summary}
\centering
\small
\begin{ruledtabular}
\begin{tabular}{lccccc}
System
& $r_{1/2}$ (kpc)
& $M_{\rm dyn}$ ($10^{8}M_\odot$)
& $M_{\star}$ ($10^{8}M_\odot$)
& $M_{\rm dyn}/M_{\star}$
& $f_{\star}^{\rm obs}$ \\
\hline

NGC 1052-DF2~\cite{Danieli:2019zyi}
& $2.70$
& $1.30\pm0.80$
& $1.00\pm0.20$
& $1.30$
& $0.30\,[-0.583,\,1.625]^{a}$ \\

NGC 1052-DF4~\cite{Shen:2023jwk}
& $2.10$
& $0.80^{+0.60}_{-0.40}$
& $0.75\pm0.20$
& $1.07$
& $0.067\,[-0.579,\,1.545]^{a}$ \\

NGC 1052-DF9~\cite{Keim:2026ogd}
& $1.47$
& $0.42^{+0.68}_{-0.37}$
& $0.71\pm0.16$
& $0.592$
& $-0.408\,[-0.943,\,1.000]^{a}$ \\

FCC 224~\cite{Buzzo2026}
& $2.52$
& $1.10^{+1.90}_{-1.00}$
& $0.85^{b}$
& $1.30^{+2.30}_{-1.10}$
& $0.30^{+2.30}_{-1.10}$ \\

FCC 240~\cite{Buzzo2026}
& $1.33$
& $0.72^{+1.35}_{-0.65}$
& $0.40^{b}$
& $1.78^{+3.34}_{-1.61}$
& $0.78^{+3.34}_{-1.61}$ \\

\end{tabular}
\end{ruledtabular}
\end{table*}

At $\delta=1$, $\mathcal{N}_{1}(r)=0$ for every separation, and the Newtonian
virial relation is recovered.
Therefore, $\delta=1$ eliminates the gravitational
correction to the Newtonian virial balance, independently
of the adopted density profile and integration region.
As $\delta$ approaches $1/2$ from above, the radial
dependence of the force approaches $r^{-1}$, associated
with flat rotation curves, although its amplitude
vanishes in the exact $\delta=1/2$ limit at fixed $\ell_0$. The reported
cluster-sample mean, $\langle\delta\rangle=0.975\pm0.004$
\cite{Shamari2026}, is close to but distinct from the Newtonian value. It does
not by itself determine $f_{\rm eff}$, which also depends on $\ell_{0}$ and the
pair-separation distribution. Since $\ell_{0}$ is not independently fixed, the
cluster values considered in Sec.~\ref{Applications} are illustrative parameter
scans rather than a unique prediction.

It is interesting to compare the characteristic scaling
of the virial corrections in the above models.
For a family of homologous spherical matter distributions
with mass $M$ and radius $R$, in the deep-MOND regime
one obtains
\begin{equation}
1+f_{\rm eff}^{\rm MOND}
\simeq C_{\rm MOND}
\sqrt{\frac{a_0R^2}{GM}},
\label{MONDscaling}
\end{equation}
where $C_{\rm MOND}$ is a dimensionless coefficient
determined by the density profile.
On the other hand, using the small-separation expansions
of the MOG and NLG kernels, we acquire
\begin{align}
f_{\rm eff}^{\rm MOG}
&\simeq C_{\rm MOG}\alpha(\mu R)^2,
\label{MOGscaling}\\
f_{\rm eff}^{\rm NLG}
&\simeq C_{\rm NLG}\frac{R}{\lambda_0},
\label{NLGscaling}
\end{align}
where the dimensionless coefficients $C_{\rm MOG}$
and $C_{\rm NLG}$ depend on the adopted profile.
The latter two expressions apply for fixed model
parameters and pair separations much smaller than the
corresponding characteristic ranges.

Therefore, while the MOND correction is controlled
by the characteristic acceleration $GM/R^2$, the MOG
and NLG corrections depend primarily on the spatial
extent of the system relative to their characteristic
length scales.
Consequently, a spatially compact but low-acceleration
system may exhibit a large MOND correction while
experiencing considerably weaker gravitational
modifications in MOG and NLG. This distinction will be
particularly relevant to the galaxy-scale applications
of the following section.

\section{Applications to galaxies and clusters}
\label{Applications}

In this section we apply the virial framework first to galaxies with reported
dynamical and stellar
mass estimates, and then to a cluster-scale gas profile. For the galaxy sample, we
compare the observed half-light mass ratios with profile-weighted model corrections,
while distinguishing stellar-only measurements from total-baryon quantities.

\subsection{Galaxy-scale comparisons}
\label{subsec:galaxy_scale_comparisons}

The observed mass discrepancy depends on the aperture and on which baryonic
components are included
\cite{Tian2024,Pradyumna:2020qrx,Li2023,Mistele2025,Sollima2012}. When the total
enclosed baryonic mass is available, we
define
\begin{equation}
    f_{\rm DM}^{\rm obs}(r)
    \equiv \frac{M_{\rm dyn}(<r)}{M_{\rm bary}(<r)}-1.
    \label{eq:observed_dm_discrepancy}
\end{equation}
For the systems considered here, the published masses are more consistently
available for the stellar component. We therefore use the stellar-only diagnostic
\begin{equation}
    f_{\star}^{\rm obs}(r)
    \equiv \frac{M_{\rm dyn}(<r)}{M_{\star}(<r)}-1,
    \label{eq:observed_stellar_discrepancy}
\end{equation}
without identifying it with $f_{\rm DM}^{\rm obs}$ when gas within the same
aperture has not been measured.

For dispersion-supported systems, we adopt the half-light estimator
\begin{equation}
    M_{\rm dyn}(<r_{1/2})
    =\frac{3\sigma_{\rm los}^{2}r_{1/2}}{G},
    \label{eq:half_light_mass_estimator}
\end{equation}
where $r_{1/2}$ is the three-dimensional half-light radius and
$\sigma_{\rm los}$ is the luminosity-weighted line-of-sight velocity dispersion
\cite{Wolf:2009tu}. This radius differs from the projected effective radius $R_{\rm
e}$.
For the systems below, we use $r_{1/2}\simeq4R_{\rm e}/3$ where required by the
adopted estimator. In Table~\ref{tab:galaxy_mass_summary} we summarize the reported
masses and the resulting stellar-only diagnostics.

For DF2, DF4, and DF9, Table \ref{tab:galaxy_mass_summary} presents the arithmetic
envelopes obtained from the separate mass endpoints.
The published summaries do not provide the joint mass
posteriors or covariances required to construct probability
intervals for these ratios.
The negative central value for DF9 follows directly from
the reported masses and does not imply a negative physical dark-matter density.
Moreover, the FCC velocity dispersions are measured within the projected  radius
$R_{\rm e}$,
while the dynamical masses refer to $r_{1/2}$. Note that the stellar-mass
uncertainties for
these two systems are not separately reported. For DF2, the global H\,{\sc i}
upper limit is
$M_{\rm H\,I}<3.15\times10^{6}(\Delta V/20\,{\rm km\,s^{-1}})^{1/2}M_\odot$
at $20\,{\rm Mpc}$ \cite{Chowdhury2019}. This limit does not give the enclosed
gas mass or constrain all gas phases. Consequently, the ratios in
Table~\ref{tab:galaxy_mass_summary} are stellar-only benchmarks, not measurements
of the total baryonic discrepancy.

\begin{table*}[t]
\caption{Profile-weighted stellar virial diagnostics within $r_{1/2}$. MOND
columns give isolated spherical results for the simple and standard interpolation
functions. MOG columns use universal spiral-fit parameters and the
mass-dependent prescription in Eq.~\eqref{eq:mog_mass_dependent_parameters}.
The NLG column uses the central spiral-fit parameters with $\mathcal{E}=0$.
The final column repeats the observed stellar-only diagnostic from
Table~\ref{tab:galaxy_mass_summary}. The model values are conditional on the
adopted profiles and parameters and have no statistical uncertainties assigned.}
\label{tab:galaxy_virial_predictions}
\centering
\small
\begin{ruledtabular}
\begin{tabular}{lcccccc}
System
& MOND simple
& MOND standard
& NLG
& MOG universal
& MOG mass-dependent
& $f_{\star}^{\rm obs}$ \\
\hline
DF2
& $7.402$ & $6.918$ & $0.648$ & $0.036$ & $0.299$
& $0.30\,[-0.583,1.625]$ \\

DF4
& $6.287$ & $5.805$ & $0.483$ & $0.021$ & $0.202$
& $0.067\,[-0.579,1.545]$ \\

DF9
& $4.343$ & $3.870$ & $0.335$ & $0.010$ & $0.118$
& $-0.408\,[-0.943,1.000]$ \\

FCC 224
& $7.195$ & $6.711$ & $0.582$ & $0.030$ & $0.260$
& $0.30^{+2.30}_{-1.10}$ \\

FCC 240
& $5.361$ & $4.882$ & $0.304$ & $0.008$ & $0.105$
& $0.78^{+3.34}_{-1.61}$ \\
\end{tabular}
\end{ruledtabular}
\end{table*}

To calculate profile-weighted virial corrections, we deproject each published
Sérsic surface-brightness profile using the Prugniel-Simien approximation
\cite{PrugnielSimien1997,Neto:1999gx},
\begin{eqnarray}
  &&  \rho_{\star}(r)
    =\rho_{0}
    \left(\frac{r}{R_{\rm e}}\right)^{-p_n}
    \exp\!\left[-b_n
    \left(\frac{r}{R_{\rm e}}\right)^{1/n}\right],
\\
&&
    p_n=1-\frac{0.6097}{n}+\frac{0.05463}{n^{2}},
    \label{eq:prugniel_simien_profile}
\end{eqnarray}
where $n$ is the Sérsic index and $b_n$ is chosen so that $R_{\rm e}$ encloses
half of the projected light. We normalize $\rho_0$ so that the stellar mass inside
$r_{1/2}$ equals the adopted value in Table~\ref{tab:galaxy_mass_summary}.
The structural inputs $(R_e,r_{1/2},n)$, with the
radii expressed in kpc, are
$(2.03,2.70,0.60)$ for DF2,
$(1.60,2.10,0.79)$ for DF4,
$(1.10,1.47,0.819)$ for DF9,
$(1.89,2.52,0.75)$ for FCC 224, and
$(1.00,1.33,0.80)$ for FCC 240
\cite{Danieli:2019zyi,Shen:2023jwk,Keim:2026ogd,Buzzo2026}.
For DF2 we use the circularized effective radius.

We integrate from $r=0$ to $R=r_{1/2}$, evaluating $U_{\rm N}$ with
Eq.~\eqref{eq:UN_spherical} and the pairwise corrections with
Eq.~\eqref{eq:DG_continuous}. For MOND, we set
$a_0=1.20\times10^{-10}\,{\rm m\,s^{-2}}$ and use the simple and standard
interpolation functions, whose inverse forms are
\begin{eqnarray}
   && \nu_{\rm simple}(y)
    =\frac{1}{2}+\sqrt{\frac{1}{4}+\frac{1}{y}},\\
&&
    \nu_{\rm standard}(y)
    =\left[
    \frac{1}{2}\left(1+\sqrt{1+\frac{4}{y^{2}}}\right)
    \right]^{1/2},
    \label{eq:mond_interpolation_functions}
\end{eqnarray}
with $ y=\frac{g_{\rm N}}{a_0}$.  We evaluate isolated spherical
profiles, noting that the environments of the Fornax
galaxies and of DF2 and DF4 may introduce additional
external-field contributions.
In MOG, we evaluate both the universal spiral-fit
parameters
$\alpha=8.89$ and $\mu=0.042\,{\rm kpc}^{-1}$ \cite{Moffat2013}, and the
mass-dependent
Moffat-Toth prescription
\cite{Moffat2013,Moffat:2007nj},
\begin{equation}
    \alpha(M)
    =\alpha_{\infty}\frac{M}{(\sqrt{M}+E)^{2}},
    \qquad
    \mu(M)=\frac{D}{\sqrt{M}},
    \label{eq:mog_mass_dependent_parameters}
\end{equation}
with $\alpha_{\infty}=10$, $E=2.5\times10^{4}M_\odot^{1/2}$, and
$D=6.25\times10^{3}M_\odot^{1/2}{\rm kpc}^{-1}$.
In the mass-dependent calculation, we use the published
total stellar mass as the source mass and assign the
resulting values of $\alpha$ and $\mu$ uniformly to
the pairwise kernel throughout the system.  For
NLG, we set $\mathcal{E}(r)=0$ and use the central spiral-fit values
$\alpha_0=10.94$ and $\mu_0=0.059\,{\rm kpc}^{-1}$. These NLG parameters are
extrapolated to the present sample. We do not propagate their quoted uncertainties
or parameter covariances into the profile-weighted values.

Table \ref{tab:galaxy_virial_predictions}  presents the profile-weighted virial
corrections alongside the observed stellar-only
diagnostics. The low characteristic accelerations
of these galaxies lead to a significant enhancement
in isolated MOND, whereas their relatively small
spatial extent suppresses the MOG and NLG corrections.
This suppression is stronger in MOG due to its
quadratic dependence on pair separation in the
compact-system limit. Therefore, even with universal
model parameters, different gravitational modifications
can yield substantially different virial corrections
for the same baryonic distribution.
The comparison with the observed stellar-only ratios
remains illustrative, since these are obtained from
half-light mass estimators rather than from the
truncated-volume virial relation.

For nonextensive gravity, adopting $\delta=0.975$,
the profile-weighted corrections range from $0.014$
to $0.017$ for $\ell_0/r_{1/2}=0.1$, from $-0.096$
to $-0.093$ for $\ell_0/r_{1/2}=1$, and from $-0.194$
to $-0.192$ for $\ell_0/r_{1/2}=10$.
These illustrative results show that both positive
and negative virial corrections may arise depending
on the adopted normalization scale.
Since $\ell_0$ is scaled with the aperture in this
comparison, the results do not constitute a test of
a universal physical length scale.

Finally, we mention that  previous rotation-curve analyses provide an independent
check of the
spiral-calibrated NLG kernel. Applying those parameters to AGC 114905, AGC
242019, and AGC 219533 gives $\chi^{2}/{\rm dof}=1.66$, $14.17$, and $5.99$,
respectively. For AGC 242019, removing the innermost data point reduces the
value to $3.78$ \cite{Roshan2022}. Thus, the fixed NLG parameters provide an
acceptable fit to AGC 114905 among these three systems, while the other two
show that the same kernel does not yield equally successful fits across the
sample.

\begin{table*}[t]
\caption{Gas-only profile-weighted virial quantities for Abell 2029 within
$R_{500}=1413.47\,{\rm kpc}$. All entries use
$U_{{\rm N},{\rm gas}}=-7.4071\times10^{55}\,{\rm J}$.
The listed $f_{\rm eff}=D_{\mathcal G}/U_{{\rm N},{\rm gas}}$ values are
conditional on omitting finite-aperture and external terms. The mass-dependent
MOG row is a gas-only control because no source-matched stellar mass profile is
used. The nonextensive results at $\delta=0.975$ are illustrative scans over
$\ell_0$, which has not been independently fixed. The final row gives the
hydrostatically inferred
benchmark, with $D_{\rm HSE}\equiv W_{\rm HSE}-U_{N,\rm gas}$
and $f_{\rm HSE}^{\rm weighted}\equiv
D_{\rm HSE}/U_{N,\rm gas}$,
rather than a theoretical model prediction.}
\label{tab:a2029_virial}
\centering
\small
\begin{ruledtabular}
\begin{tabular}{lccc}
Model & Parameter prescription & $D_{\mathcal G}$  or $D_{\rm HSE}$ ($10^{55}\,{\rm
J}$)
& $f_{\rm eff}$ \\
\hline
MOND, simple interpolation
& isolated, $a_0=1.20\times10^{-10}\,{\rm m\,s^{-2}}$
& $-19.4572$ & $2.6268$ \\

MOND, standard interpolation
& isolated, $a_0=1.20\times10^{-10}\,{\rm m\,s^{-2}}$
& $-16.0718$ & $2.1698$ \\

MOG, universal parameters
& $\alpha=8.89$, $\mu=0.042\,{\rm kpc}^{-1}$
& $-65.5017$ & $8.8431$ \\

MOG, mass-dependent gas-only control
& $M=M_{\rm gas}$, $\alpha=9.9551$,
$\mu=5.633\times10^{-4}\,{\rm kpc}^{-1}$
& $-7.2846$ & $0.9835$ \\

Nonlocal gravity
& $\alpha_0=10.94$, $\mu_0=0.059\,{\rm kpc}^{-1}$, $\mathcal{E}=0$
& $-80.8879$ & $10.9203$ \\

Nonextensive gravity
& $\delta=1$
& $0$ & $0$ \\

Nonextensive gravity
& $\delta=0.975$, $\ell_0=0.1\,{\rm kpc}$
& $-3.3015$ & $0.4457$ \\

Nonextensive gravity
& $\delta=0.975$, $\ell_0=1\,{\rm kpc}$
& $-2.1370$ & $0.2885$ \\

Nonextensive gravity
& $\delta=0.975$, $\ell_0=10\,{\rm kpc}$
& $-1.0991$ & $0.1484$ \\

Nonextensive gravity
& $\delta=0.975$, $\ell_0=100\,{\rm kpc}$
& $-0.1740$ & $0.0235$ \\

Nonextensive gravity
& $\delta=0.975$, $\ell_0=1000\,{\rm kpc}$
& $+0.6504$ & $-0.0878$ \\

Hydrostatic benchmark
& X-COP mass profile
& $-51.9745$
& $7.0168$ \\
\end{tabular}
\end{ruledtabular}
\end{table*}

\subsection{Cluster-scale calculation and robustness: Abell 2029}
\label{subsec:abell2029}

We calculate the profile-weighted virial terms for Abell 2029 using the
X-COP hydrostatic-mass and intracluster-gas profiles
\cite{Ettori:2018tus,Ghirardini:2018byi}. The adopted redshift is $z=0.0766$. We
adopt a spatially flat $\Lambda$CDM background
with $H_0=70\,{\rm km\,s^{-1}\,Mpc^{-1}}$
and $\Omega_{\rm m}=0.3$. We
define
$R_{500}$ by
\begin{equation}
    M_{\rm HSE}(<R_{500})
    =\frac{4\pi}{3}\,500\,\rho_{\rm crit}(z)R_{500}^{3},
    \label{eq:a2029_r500}
\end{equation}
where $M_{\rm HSE}$ is the released hydrostatic mass profile and
$\rho_{\rm crit}(z)$ is the critical density at the cluster redshift. Solving
Eq.~\eqref{eq:a2029_r500} gives $R_{500}=1413.47\,{\rm kpc}$, consistent with
the published X-COP value $1414\pm16\,{\rm kpc}$ and
$M_{500}=(8.65\pm0.29)\times10^{14}M_\odot$ \cite{Ettori:2018tus}. The mass read
from the adopted profile at this radius is
$M_{\rm HSE}(<R_{500})=8.6413\times10^{14}M_\odot$.

We convert the deprojected electron-density profile to gas density using
$\rho_{\rm gas}(r)=\mu_e m_p n_e(r)$ with $\mu_e=1.17$, and calculate
\begin{align}
    M_{\rm gas}(<R)
    &=4\pi\int_{0}^{R}\rho_{\rm gas}(r)r^{2}\,{\rm d}r,
    \label{eq:a2029_mgas}\\
    U_{{\rm N},{\rm gas}}(<R)
    &=-4\pi G\int_{0}^{R}
    \rho_{\rm gas}(r)M_{\rm gas}(<r)r\,{\rm d}r .
    \label{eq:a2029_un}
\end{align}
For the numerical integrations we employ
shape-preserving piecewise cubic interpolation,
in logarithmic coordinates for the electron-density
profile and in linear coordinates for the hydrostatic
mass profile.
The electron density is taken to be constant
inside the innermost measured radius, while
the hydrostatic mass profile is continued using
an NFW form.
The radial virial integrals are evaluated using
Gauss-Legendre quadrature.
At $R=R_{500}$, these integrals give
\begin{eqnarray}
  &&  M_{\rm gas}(<R_{500})=1.2313\times10^{14}M_\odot,
  \\
   && U_{{\rm N},{\rm gas}}(<R_{500})=-7.4071\times10^{55}\,{\rm J}.
    \label{eq:a2029_gas_virial_inputs}
\end{eqnarray}
The resulting gas fraction, $M_{\rm gas}/M_{\rm HSE}=0.142$, agrees with the
published X-COP value $f_{{\rm gas},500}=0.141\pm0.005$
\cite{Eckert:2018mlz}. For reference, the corresponding gas-only
observational
discrepancy is
\begin{equation}
    f_{\rm gas}^{\rm obs}(R_{500})
    \equiv \frac{M_{\rm HSE}(<R_{500})}{M_{\rm gas}(<R_{500})}-1
    =6.0183.
    \label{eq:a2029_fgas_obs}
\end{equation}
This is not the total-baryon discrepancy, since the stellar component is not
included in $M_{\rm gas}$.
In order to construct a hydrostatically inferred
diagnostic with the same radial weighting as the
theoretical virial corrections, we additionally define
\begin{equation}
W_{\rm HSE}(<R)
=-4\pi G\int_0^R
\rho_{\rm gas}(r)M_{\rm HSE}(<r)r\,dr,
\label{WHSE}
\end{equation}
and the corresponding profile-weighted discrepancy
\begin{equation}
f_{\rm HSE}^{\rm weighted}(R)
\equiv
\frac{W_{\rm HSE}(<R)}
{U_{N,\rm gas}(<R)}-1.
\label{fHSEweighted}
\end{equation}
Unlike the enclosed mass ratio, this quantity
incorporates the radial distribution of the
hydrostatically inferred acceleration using the same
gas weighting as the theoretical calculations.

Performing the integration using the adopted X-COP
profiles, we obtain
\begin{equation}
W_{\rm HSE}(<R_{500})
=-5.9382\times10^{56}\,{\rm J},
\end{equation}
which leads to
\begin{equation}
f_{\rm HSE}^{\rm weighted}(R_{500})=7.0168.
\end{equation}
Interestingly, the profile-weighted discrepancy is
larger than the enclosed-mass discrepancy of
Eq.~(\ref{eq:a2029_fgas_obs}), reflecting the radial variation of
the hydrostatically inferred mass discrepancy.

\begin{figure*}[t]
    \centering
    \includegraphics[width=0.9\textwidth]
    {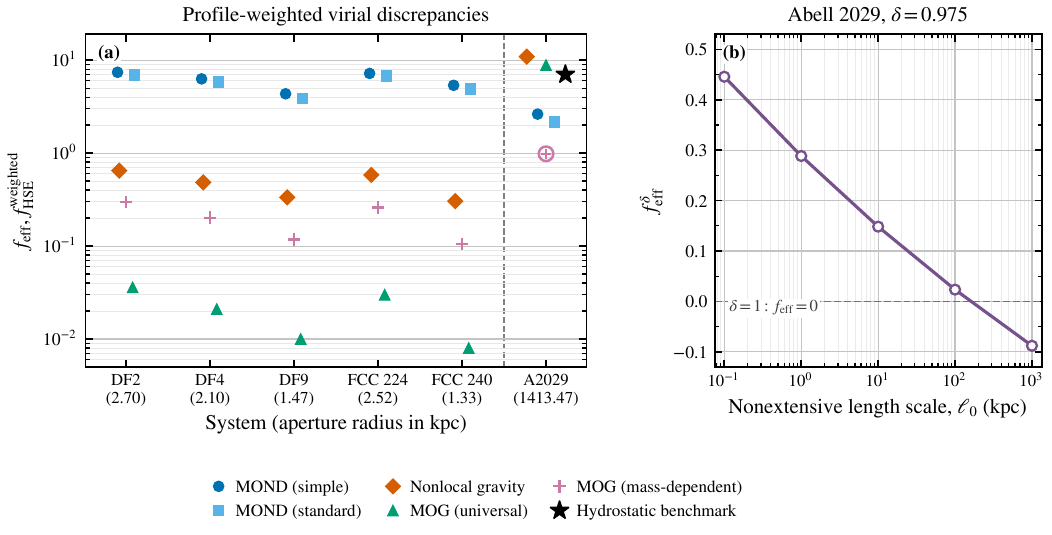}
    \caption{{\it{
     Profile-weighted virial discrepancies for the adopted
galaxy and cluster profiles.
(a) Model predictions for the five galaxy candidates
within their three-dimensional half-light radii and
for Abell 2029 within $R_{500}$.
The aperture radii are given in parentheses in kpc.
The open circled cross denotes the mass-dependent MOG
calculation with $M=M_{\rm gas}$, while the black star
corresponds to the profile-weighted hydrostatic
benchmark $f_{\rm HSE}^{\rm weighted}=7.0168$.
(b) Nonextensive-gravity correction for Abell 2029
at $\delta=0.975$ as a function of the normalization
length scale $\ell_0$.
The horizontal dashed line corresponds to the
Newtonian limit $\delta=1$.
The results are conditional on the adopted profiles
and parameter prescriptions and do not constitute
complete observational virial tests.
     }}}
    \label{figure1}
\end{figure*}

Table \ref{tab:a2029_virial}  presents the virial corrections for Abell
2029 using the parameter prescriptions of the galaxy
analysis. In contrast to the galaxy-scale results,
the large characteristic pair separations bring the
universal-parameter MOG and NLG corrections close
to their asymptotic values $\alpha$ and $\alpha_0$,
respectively.

Comparing with the profile-weighted hydrostatic
discrepancy, we observe that isolated MOND and
mass-dependent MOG underestimate the inferred
gravitational enhancement, while universal-parameter
MOG and NLG overestimate it.
Universal-parameter MOG yields the closest central
value among the considered prescriptions.
Nevertheless, this gas-only comparison remains
subject to hydrostatic uncertainties and the omission
of stellar and exterior-mass contributions.

Varying $R_{500}$ across the published range
$1414\pm16\,{\rm kpc}$ changes $M_{\rm gas}$ by about $1.3\%$ and
$U_{{\rm N},{\rm gas}}$ by about $1.7\%$. Across this aperture range, the
MOND values vary from $2.616$ to $2.638$ for the simple interpolation
function and from $2.160$ to $2.181$ for the standard function, while the
universal MOG and NLG ratios remain close to $8.843$ and $10.921$.
Varying the central X-COP density bins changes $M_{\rm gas}$ by about
$2.8\%$ and $U_{{\rm N},{\rm gas}}$ by about $5.1\%$. This is a
sensitivity envelope rather than a joint uncertainty interval, since the
bin-to-bin covariance is unavailable. Numerical interpolation and
inner-profile continuation change the results by less than $0.03\%$.
Within the same aperture range, the profile-weighted
hydrostatic discrepancy varies from $7.00$ to $7.03$,
while using the lower and upper gas-density endpoints
gives values between $6.84$ and $7.20$.
These ranges quantify the sensitivity to the adopted
aperture and gas density, without propagating the
hydrostatic mass uncertainties, and do not constitute
statistical confidence intervals.

The assumed density profile has a larger effect on the Newtonian energy.
Using the alternative gas density profile of
Vikhlinin et al. \cite{Vikhlinin:2005mp},
the corresponding radius $R_{500}=1362$ kpc gives
$M_{\rm gas}=9.97\times10^{13}M_\odot$ and
$U_{{\rm N},{\rm gas}}=-5.07\times10^{55}\,{\rm J}$. At the common radius
$R=1413.47\,{\rm kpc}$, the corresponding values are
$1.038\times10^{14}M_\odot$ and
$-5.33\times10^{55}\,{\rm J}$. The MOND ratios are more sensitive to
this profile choice, while the NLG and universal MOG ratios remain near
their large-separation values. Furthermore, the parameter variations give
$f_{\rm eff}^{\rm NLG}$ from $8.37$ to $13.48$ when $\alpha_0$ varies
over $10.94\pm2.56$, and from $10.87$ to $10.93$ when $\mu_0$ varies
over $0.059\pm0.028\,{\rm kpc}^{-1}$. These are one-parameter ranges,
not a joint confidence interval, because the parameter covariance is
unavailable. A $20\%$ variation of $a_0$ gives MOND ranges from $2.31$
to $2.92$ for the simple function and from $1.85$ to $2.46$ for the
standard function. The nonextensive prediction remains dependent on the
unspecified $\ell_0$. X-COP estimates a nonthermal pressure fraction at
$R_{500}$ of $6.0^{+5.8}_{-5.7}\%$ \cite{Eckert:2018mlz,Ettori:2021bug}. This informs
the hydrostatic-mass systematic, but does not determine the surface,
mass-flux, or tidal contribution $\mathcal{B}_{\mathcal V}$.

Previous applications of NLG to rich clusters have
reported consistency between the dynamical and measured
baryonic masses \cite{Rahvar2014}, while MOND studies
of X-COP clusters have examined the external-field
effect and hydrostatic bias \cite{Kelleher2024}.
Although these analyses are not directly equivalent
to the virial calculation performed here, they motivate
the extension of the present framework to complete
cluster baryonic profiles.
In particular, the inclusion of stellar baryons,
exterior-mass contributions, and the relevant surface
and environmental terms would allow a more complete
assessment of the cluster virial balance.

In Fig. \ref{figure1} we summarize the galaxy- and cluster-scale
virial corrections, illustrating their markedly
different behavior across astrophysical scales.
Additionally, in panel (b) we show the sensitivity of the
nonextensive correction to the assumed length scale
$\ell_0$. As we observe, while MOND yields larger virial corrections
at galactic scales, MOG and nonlocal gravity with universal
parameters exhibit the opposite behavior, leading to
significantly larger corrections at cluster scales.

\section{Conclusions}
\label{Conclusions}

In this work we developed a generalized virial framework to investigate the behavior
of modified gravity across astrophysical scales, motivated by the existence of
galaxies whose inner dynamics can be consistent with their enclosed baryonic masses.
In particular, we derived the virial relations for particle and continuous systems,
expressing the effective virial discrepancy in terms of the gravitational correction
to the Newtonian contribution. We applied the obtained expressions to MOND, MOG,
nonlocal gravity, and nonextensive gravity, treating the former at the field level
and the remaining models through their pairwise force corrections.

An interesting feature of our analysis is that while in MOND the virial correction is
controlled by the characteristic acceleration of the system, in MOG and nonlocal
gravity it depends primarily on the distribution of pair separations relative to the
characteristic length scales of the theories. Therefore, a spatially compact system
with low characteristic acceleration may exhibit a significant gravitational
enhancement in MOND while remaining close to the Newtonian regime in MOG. Indeed, for
the five dark-matter-deficient galaxy candidates considered, isolated MOND yields
effective virial discrepancies between approximately $3.9$ and $7.4$, nonlocal
gravity between $0.30$ and $0.65$, and MOG with universal parameters between $0.008$
and $0.036$. The mass-dependent MOG prescription gives intermediate values, while in
nonextensive gravity both the magnitude and the sign of the correction depend on
$\delta$ and $\ell_0$.

At cluster scales, considering the intracluster-gas profile of Abell 2029 within
$R_{500}$, we obtained a qualitatively different behavior. The isolated MOND
corrections range from $2.17$ to $2.63$, while universal-parameter MOG and nonlocal
gravity approach their asymptotic values, yielding $8.84$ and $10.92$, respectively.
For comparison, the profile-weighted hydrostatic
discrepancy is approximately $7.02$, lying between
the isolated MOND and universal-parameter MOG results.
Furthermore, the Newtonian gas contribution is more sensitive to the adopted density
profile than to the observational uncertainty in $R_{500}$. These findings reveal the
importance of the spatial distribution of matter, apart from its total mass, in
testing modified gravity.

Although a complete observational comparison requires matched baryonic and dynamical
profiles and appropriate boundary and environmental contributions, our analysis
demonstrates the potential of simultaneous galaxy- and cluster-scale investigations.
In particular, the requirement that a common gravitational prescription can
accommodate systems with both small and large dynamical mass discrepancies may impose
significant restrictions on the form and parameters of gravitational modifications.
Therefore, extending the present analysis to larger samples of galaxies and clusters,
including potential baryon-consistent cluster candidates, would be particularly
interesting.

The framework can be applied to other theories of gravity, too.
Among these, examining theories that have fundamentally
different geometrical foundations but similar weak-field
behavior, such as Weyl and Cotton gravity, would be
interesting, in order to investigate whether they lead
to distinguishable predictions for extended matter
distributions. Thus, the constructed framework, with
future complementary data, opens a new way to address several important
questions about the universality of the characteristic parameters of modified gravity
theories  across different scales, the existence of universal constants, and whether
the matter distribution together with the parameters of a theory is sufficient to
describe the observations.
In particular, extending our analysis to globular clusters is interesting, since
not only the hierarchy of astrophysical structures would be complete, but we might
also find an explanation for unusual cases among them (which exhibit non-Keplerian
dynamics without dark matter) in terms of the pair-separation distribution.
These studies will be performed in future projects.

\begin{acknowledgments}
This work is based upon research funded by Shiraz University under
project No. 5LPP2M82894. ENS  acknowledges the contributions of
the LISA CosWG  and  COST Actions
 CA21106 ``COSMIC WISPers
in the Dark Universe: Theory, astrophysics and experiments'',  CA21136
``Addressing observational tensions in cosmology with
  systematics and fundamental physics (CosmoVerse)'',    CA23130
``Bridging high and low energies in search of quantum gravity
(BridgeQG)'', and CA24101 ``Testing Fundamental Physics with
Seismology''. At the final stage of this work  the authors used AI
tools to enhance readability and language.
 \end{acknowledgments}

%%%%%%%%%%%%%%%%%%%%%%%%%%%%%%%%%%%%%%%%%%%%%%%%%%%%%%%%%%%%%%%%%%%%%%%%%%%%%%%%%%%%%
%%%%%%%%%%%%%%%%%%%%%%%%%%


\begin{thebibliography}{99}



%\cite{Zwicky1933}
\bibitem{Zwicky1933}
F.~Zwicky,
%``Die Rotverschiebung von extragalaktischen Nebeln,''
Helv. Phys. Acta \textbf{6}, 110-127 (1933)
[English translation:  [\href{https://arxiv.org/abs/1711.01693}{arXiv:1711.01693
[astro-ph.IM]}]].





%\cite{Oort1932}
\bibitem{Oort1932}
J.~H.~Oort,
%``The Force Exerted by the Stellar System in the Direction Perpendicular to the
%Galactic Plane and Some Related Problems,''
Bull. Astron. Inst. Netherlands \textbf{6}, 249-287 (1932).

%\cite{Rubin1970}
\bibitem{Rubin1970}
V.~C.~Rubin and W.~K.~Ford, Jr.,
%``Rotation of the Andromeda Nebula from a Spectroscopic Survey of Emission
%Regions,''
Astrophys. J. \textbf{159}, 379-403 (1970).

%\cite{Rubin1978}
\bibitem{Rubin1978}
V.~C.~Rubin, N.~Thonnard and W.~K.~Ford, Jr.,
%``Extended Rotation Curves of High-Luminosity Spiral Galaxies. IV. Systematic
%Dynamical Properties, Sa through Sc,''
Astrophys. J. Lett. \textbf{225}, L107-L111 (1978).

%\cite{Rubin1980}
\bibitem{Rubin1980}
V.~C.~Rubin, N.~Thonnard and W.~K.~Ford, Jr.,
%``Rotational Properties of 21 SC Galaxies with a Large Range of Luminosities and
%Radii, from NGC 4605 (R=4kpc) to UGC 2885 (R=122kpc),''
Astrophys. J. \textbf{238}, 471-487 (1980).

%\cite{Persic1996}
\bibitem{Persic1996}
M.~Persic, P.~Salucci and F.~Stel,
%``The Universal Rotation Curve of Spiral Galaxies: I. The Dark Matter Connection,''
Mon. Not. Roy. Astron. Soc. \textbf{281}, no.1, 27-47 (1996)
[\href{https://arxiv.org/abs/astro-ph/9506004}{arXiv:astro-ph/9506004 [astro-ph]}].

%\cite{Blandford1991}
\bibitem{Blandford1991}
R.~D.~Blandford, A.~B.~Saust, T.~G.~Brainerd and J.~V.~Villumsen,
%``The Distortion of Distant Galaxy Images by Large-Scale Structure,''
Mon. Not. Roy. Astron. Soc. \textbf{251}, no.4, 600-627 (1991).



%\cite{Kravtsov2012}
\bibitem{Kravtsov2012}
A.~V.~Kravtsov and S.~Borgani,
%``Formation of Galaxy Clusters,''
Ann. Rev. Astron. Astrophys. \textbf{50}, 353-409 (2012)
[\href{https://arxiv.org/abs/1205.5556}{arXiv:1205.5556 [astro-ph.CO]}].


%\cite{Roupas:2013xga}
\bibitem{Roupas:2013xga}
Z.~Roupas, M.~Axenides, G.~Georgiou and E.~N.~Saridakis,
%``Galaxy clusters and structure formation in quintessence versus phantom dark energy
%universe,''
Phys. Rev. D \textbf{89}, no.8, 083002 (2014)
[\href{https://arxiv.org/abs/1312.4893}{arXiv:1312.4893 [astro-ph.CO]}].




%\cite{Blumenthal1984}
\bibitem{Blumenthal1984}
G.~R.~Blumenthal, S.~M.~Faber, J.~R.~Primack and M.~J.~Rees,
%``Formation of galaxies and large-scale structure with cold dark matter,''
Nature \textbf{311}, 517-525 (1984)
[\href{https://doi.org/10.1038/311517a0}{doi:10.1038/311517a0}].


%\cite{White1978}
\bibitem{White1978}
S.~D.~M.~White and M.~J.~Rees,
%``Core condensation in heavy halos: A two-stage theory for galaxy formation and
%clustering,''
Mon. Not. Roy. Astron. Soc. \textbf{183}, no.3, 341-358 (1978)
[\href{https://doi.org/10.1093/mnras/183.3.341}{doi:10.1093/mnras/183.3.341}].


%\cite{Mandelbaum2006}
\bibitem{Mandelbaum2006}
R.~Mandelbaum \textit{et al.},
%``Galaxy halo masses and satellite fractions from galaxy-galaxy lensing in the Sloan
%Digital Sky Survey: stellar mass, luminosity, morphology and environment
%dependencies,''
Mon. Not. Roy. Astron. Soc. \textbf{368}, no.2, 715-731 (2006)
[\href{https://arxiv.org/abs/astro-ph/0511164}{arXiv:astro-ph/0511164 [astro-ph]}].



%\cite{Behroozi2010}
\bibitem{Behroozi2010}
P.~S.~Behroozi, C.~Conroy and R.~H.~Wechsler,
%``A Comprehensive Analysis of Uncertainties Affecting the Stellar Mass-Halo Mass
%Relation for $0<z<4$,''
Astrophys. J. \textbf{717}, no.2, 379-403 (2010)
[\href{https://arxiv.org/abs/1001.0015}{arXiv:1001.0015 [astro-ph.CO]}].

%\cite{Moster2010}
\bibitem{Moster2010}
B.~P.~Moster, R.~S.~Somerville, C.~Maulbetsch \textit{et al.},
%``Constraints on the Relationship between Stellar Mass and Halo Mass at Low and High
%Redshift,''
Astrophys. J. \textbf{710}, no.2, 903-923 (2010)
[\href{https://arxiv.org/abs/0903.4682}{arXiv:0903.4682 [astro-ph.CO]}].







%\cite{XENONnT2025}
\bibitem{XENONnT2025}
E.~Aprile \textit{et al.} (XENON Collaboration),
%``WIMP Dark Matter Search Using a 3.1 Tonne-Year Exposure of the XENONnT
%Experiment,''
Phys. Rev. Lett. \textbf{135}, no.22, 221003 (2025)
[\href{https://arxiv.org/abs/2502.18005}{arXiv:2502.18005 [hep-ex]}].

%\cite{LZ2025}
\bibitem{LZ2025}
J.~Aalbers \textit{et al.} (LZ Collaboration),
%``Dark Matter Search Results from 4.2 Tonne-Years of Exposure of the LUX-ZEPLIN (LZ)
%Experiment,''
Phys. Rev. Lett. \textbf{135}, no.1, 011802 (2025)
[\href{https://arxiv.org/abs/2410.17036}{arXiv:2410.17036 [hep-ex]}].



%\cite{Navarro1997}
\bibitem{Navarro1997}
J.~F.~Navarro, C.~S.~Frenk and S.~D.~M.~White,
%``A Universal Density Profile from Hierarchical Clustering,''
Astrophys. J. \textbf{490}, no.2, 493-508 (1997)
[\href{https://arxiv.org/abs/astro-ph/9611107}{arXiv:astro-ph/9611107 [astro-ph]}].

%\cite{Springel2008}
\bibitem{Springel2008}
V.~Springel, J.~Wang, M.~Vogelsberger \textit{et al.},
%``The Aquarius Project: the subhaloes of galactic haloes,''
Mon. Not. Roy. Astron. Soc. \textbf{391}, no.4, 1685-1711 (2008)
[\href{https://arxiv.org/abs/0809.0898}{arXiv:0809.0898 [astro-ph]}].


%\cite{deBlok2010}
\bibitem{deBlok2010}
W.~J.~G.~de Blok,
%``The Core-Cusp Problem,''
Adv. Astron. \textbf{2010}, 789293 (2010)
[\href{https://arxiv.org/abs/0910.3538}{arXiv:0910.3538 [astro-ph.CO]}].

%\cite{Oh2015}
\bibitem{Oh2015}
S.-H.~Oh, D.~A.~Hunter, E.~Brinks \textit{et al.},
%``High-resolution Mass Models of Dwarf Galaxies from LITTLE THINGS,''
Astron. J. \textbf{149}, 180 (2015)
[\href{https://arxiv.org/abs/1502.01281}{arXiv:1502.01281 [astro-ph.GA]}].





%\cite{Read2017}
\bibitem{Read2017}
J.~I.~Read, G.~Iorio, O.~Agertz and F.~Fraternali,
%``The stellar mass-halo mass relation of isolated field dwarfs: a critical test of
%$\Lambda$CDM at the edge of galaxy formation,''
Mon. Not. Roy. Astron. Soc. \textbf{467}, no.2, 2019-2038 (2017)
[\href{https://arxiv.org/abs/1607.03127}{arXiv:1607.03127 [astro-ph.GA]}].

%\cite{Klypin1999}
\bibitem{Klypin1999}
A.~Klypin, A.~V.~Kravtsov, O.~Valenzuela and F.~Prada,
%``Where Are the Missing Galactic Satellites?,''
Astrophys. J. \textbf{522}, no.1, 82-92 (1999)
[\href{https://arxiv.org/abs/astro-ph/9901240}{arXiv:astro-ph/9901240 [astro-ph]}].

%\cite{Moore1999}
\bibitem{Moore1999}
B.~Moore, S.~Ghigna, F.~Governato \textit{et al.},
%``Dark Matter Substructure within Galactic Halos,''
Astrophys. J. Lett. \textbf{524}, no.1, L19-L22 (1999)
[\href{https://arxiv.org/abs/astro-ph/9907411}{arXiv:astro-ph/9907411 [astro-ph]}].

%\cite{BoylanKolchin2011}
\bibitem{BoylanKolchin2011}
M.~Boylan-Kolchin, J.~S.~Bullock and M.~Kaplinghat,
%``Too big to fail? The puzzling darkness of massive Milky Way subhaloes,''
Mon. Not. Roy. Astron. Soc. \textbf{415}, no.1, L40-L44 (2011)
[\href{https://arxiv.org/abs/1103.0007}{arXiv:1103.0007 [astro-ph.CO]}].

%\cite{Pontzen2012}
\bibitem{Pontzen2012}
A.~Pontzen and F.~Governato,
%``How supernova feedback turns dark matter cusps into cores,''
Mon. Not. Roy. Astron. Soc. \textbf{421}, no.4, 3464-3471 (2012)
[\href{https://arxiv.org/abs/1106.0499}{arXiv:1106.0499 [astro-ph.CO]}].

%\cite{BenitezLlambay2019}
\bibitem{BenitezLlambay2019}
A.~Ben\'itez-Llambay, C.~S.~Frenk, A.~D.~Ludlow and J.~F.~Navarro,
%``Baryon-induced dark matter cores in the EAGLE simulations,''
Mon. Not. Roy. Astron. Soc. \textbf{488}, no.2, 2387-2404 (2019)
[\href{https://arxiv.org/abs/1810.04186}{arXiv:1810.04186 [astro-ph.GA]}].

%\cite{Kanehisa2025}
\bibitem{Kanehisa2025}
K.~J.~Kanehisa, M.~S.~Pawlowski and N.~Libeskind,
%``Andromeda's asymmetric satellite system as a challenge to cold dark matter
%cosmology,''
Nature Astron. \textbf{9}, 692-701 (2025)
[\href{https://arxiv.org/abs/2504.08047}{arXiv:2504.08047 [astro-ph.GA]}].


%\cite{Bournaud2007}
\bibitem{Bournaud2007}
F.~Bournaud \textit{et al.},
%``Missing Mass in Collisional Debris from Galaxies,''
Science \textbf{316}, no.5828, 1166-1169 (2007)
[\href{https://arxiv.org/abs/0705.1356}{arXiv:0705.1356 [astro-ph]}].

%\cite{Gentile2007}
\bibitem{Gentile2007}
G.~Gentile, B.~Famaey, F.~Combes \textit{et al.},
%``Tidal dwarf galaxies as a test of fundamental physics,''
Astron. Astrophys. \textbf{472}, no.2, L25-L28 (2007)
[\href{https://arxiv.org/abs/0706.1976}{arXiv:0706.1976 [astro-ph]}].

%\cite{Lelli2015}
\bibitem{Lelli2015}
F.~Lelli \textit{et al.},
%``Gas dynamics in tidal dwarf galaxies: disc formation at $z=0$,''
Astron. Astrophys. \textbf{584}, A113 (2015)
[\href{https://arxiv.org/abs/1509.05404}{arXiv:1509.05404 [astro-ph.GA]}].

%\cite{vanDokkum2018}
\bibitem{vanDokkum2018}
P.~van Dokkum \textit{et al.},
%``A galaxy lacking dark matter,''
Nature \textbf{555}, 629-632 (2018)
[\href{https://arxiv.org/abs/1803.10237}{arXiv:1803.10237 [astro-ph.GA]}].

%\cite{vanDokkum2019}
\bibitem{vanDokkum2019}
P.~van Dokkum, S.~Danieli, R.~Abraham, C.~Conroy and A.~J.~Romanowsky,
%``A Second Galaxy Missing Dark Matter in the NGC 1052 Group,''
Astrophys. J. Lett. \textbf{874}, no.1, L5 (2019)
[\href{https://arxiv.org/abs/1901.05973}{arXiv:1901.05973 [astro-ph.GA]}].

%\cite{Danieli:2019zyi}
\bibitem{Danieli:2019zyi}
S.~Danieli, P.~van Dokkum, C.~Conroy, R.~Abraham and A.~J.~Romanowsky,
%``Still Missing Dark Matter: KCWI High-Resolution Stellar Kinematics of
%NGC1052-DF2,''
Astrophys. J. Lett. \textbf{874}, no.1, L12 (2019)
[\href{https://arxiv.org/abs/1901.03711}{arXiv:1901.03711 [astro-ph.GA]}].

%\cite{Guo2020}
\bibitem{Guo2020}
Q.~Guo, H.~Hu, Z.~Zheng \textit{et al.},
%``Further evidence for a population of dark-matter-deficient dwarf galaxies,''
Nature Astron. \textbf{4}, 246-251 (2020)
[\href{https://arxiv.org/abs/1908.00046}{arXiv:1908.00046 [astro-ph.GA]}].

%\cite{ManceraPina2019}
\bibitem{ManceraPina2019}
P.~E.~Mancera Pi\~na \textit{et al.},
%``Off the baryonic Tully-Fisher relation: a population of baryon-dominated
%ultra-diffuse galaxies,''
Astrophys. J. Lett. \textbf{883}, no.2, L33 (2019)
[\href{https://arxiv.org/abs/1909.01363}{arXiv:1909.01363 [astro-ph.GA]}].

%\cite{Chen2024}
\bibitem{Chen2024}
C.-Y.~Chen and C.-Y.~Hwang,
%``Six spiral galaxies lacking dark matter,''
Sci. Rep. \textbf{14}, 17268 (2024)
[\href{https://doi.org/10.1038/s41598-024-68144-w}{doi:10.1038/s41598-024-68144-w}].

%\cite{Romanowsky2024}
\bibitem{Romanowsky2024}
A.~J.~Romanowsky, E.~Cabrera and S.~R.~Janssens,
%``A candidate dark matter deficient dwarf galaxy in the Fornax cluster identified
%through overluminous star clusters,''
Res. Notes AAS \textbf{8}, no.8, 202 (2024)
[\href{https://arxiv.org/abs/2408.12663}{arXiv:2408.12663 [astro-ph.GA]}].


%\cite{Shen:2023jwk}
\bibitem{Shen:2023jwk}
Z.~Shen, P.~van Dokkum and S.~Danieli,
%``Confirmation of an Anomalously Low Dark Matter Content for the Galaxy NGC 1052-DF4
%from Deep, High-resolution Continuum Spectroscopy,''
Astrophys. J. \textbf{957}, no.1, 6 (2023)
%doi:10.3847/1538-4357/acfa70
[\href{https://arxiv.org/abs/2309.08592}{arXiv:2309.08592 [astro-ph.GA]}].






%\cite{Buzzo2025}
\bibitem{Buzzo2025}
M.~L.~Buzzo, D.~A.~Forbes, A.~J.~Romanowsky \textit{et al.},
%``A new class of dark matter-free dwarf galaxies? I. Clues from FCC 224, NGC
%1052-DF2, and NGC 1052-DF4,''
Astron. Astrophys. \textbf{695}, A124 (2025)
[\href{https://arxiv.org/abs/2502.05405}{arXiv:2502.05405 [astro-ph.GA]}].

%\cite{Tang2025}
\bibitem{Tang2025}
Y.~Tang \textit{et al.},
%``An unexplained origin for the unusual globular cluster system in the ultra-diffuse
%galaxy FCC 224,''
Astrophys. J. \textbf{982}, 1 (2025)
[\href{https://arxiv.org/abs/2501.10665}{arXiv:2501.10665 [astro-ph.GA]}].

%\cite{Keim:2026ogd}
\bibitem{Keim:2026ogd}
M.~A.~Keim, P.~van Dokkum, Z.~Shen, S.~Danieli and I.~Pasha,
%``A third galaxy missing dark matter along a trail of galaxies in the NGC 1052
%field,''
Astrophys. J. \textbf{1004}, 210 (2026)
[\href{https://arxiv.org/abs/2603.15860}{arXiv:2603.15860 [astro-ph.GA]}].



%\cite{Buzzo2026}
\bibitem{Buzzo2026}
M.~L.~Buzzo, P.~van Dokkum, M.~Hilker, D.~A.~Forbes,
A.~J.~Romanowsky and Y.~Tang,
%``Dark-matter-deficient twins: FCC 224 and FCC 240 as possible analogs of NGC
%1052-DF2 and DF4,''
Astrophys. J. \textbf{1005}, 15 (2026)
%doi:10.3847/1538-4357/ae7349
[\href{https://arxiv.org/abs/2605.24099}{arXiv:2605.24099 [astro-ph.GA]}].





%\cite{CANTATA:2021asi}
\bibitem{CANTATA:2021asi}
E.~N.~Saridakis \textit{et al.},
{\it {Modified Gravity and Cosmology. An Update by the CANTATA Network,}}
Springer  (2021),
[\href{https://arxiv.org/abs/2105.12582}{arXiv:2105.12582  [gr-qc]}].




%\cite{Nojiri:2003ft}
\bibitem{Nojiri:2003ft}
S.~Nojiri and S.~D.~Odintsov,
%``Modified gravity with negative and positive powers of the curvature: Unification
%of the inflation and of the cosmic acceleration,''
Phys. Rev. D \textbf{68}, 123512 (2003)
[\href{https://arxiv.org/abs/hep-th/0307288}{arXiv:hep-th/0307288}].





%\cite{Capozziello:2011et}
\bibitem{Capozziello:2011et}
S.~Capozziello and M.~De Laurentis,
%``Extended Theories of Gravity,''
Phys. Rept. \textbf{509}, 167-321 (2011)
[\href{https://arxiv.org/abs/1108.6266}{arXiv:1108.6266  [gr-qc]}].


%\cite{Clifton:2011jh}
\bibitem{Clifton:2011jh}
T.~Clifton, P.~G.~Ferreira, A.~Padilla and C.~Skordis,
%``Modified Gravity and Cosmology,''
Phys. Rept. \textbf{513}, 1-189 (2012)
[\href{https://arxiv.org/abs/1106.2476}{arXiv:1106.2476 [astro-ph.CO]}].



%\cite{Cai:2015emx}
\bibitem{Cai:2015emx}
Y.~F.~Cai, S.~Capozziello, M.~De Laurentis and E.~N.~Saridakis,
%``f(T) teleparallel gravity and cosmology,''
Rept. Prog. Phys. \textbf{79}, no.10, 106901 (2016)
[\href{https://arxiv.org/abs/1511.07586}{arXiv:1511.07586 [gr-qc]}].


%\cite{Nojiri:2017ncd}
\bibitem{Nojiri:2017ncd}
S.~Nojiri, S.~D.~Odintsov and V.~K.~Oikonomou,
%``Modified Gravity Theories on a Nutshell: Inflation, Bounce and Late-time
%Evolution,''
Phys. Rept. \textbf{692}, 1-104 (2017)
[\href{https://arxiv.org/abs/1705.11098}{arXiv:1705.11098 [gr-qc]}].



%\cite{Chen:2019ftv}
\bibitem{Chen:2019ftv}
Z.~Chen, W.~Luo, Y.~F.~Cai and E.~N.~Saridakis,
%``New test on general relativity and $f(T)$ torsional gravity from galaxy-galaxy
%weak lensing surveys,''
Phys. Rev. D \textbf{102}, no.10, 104044 (2020)
[\href{https://arxiv.org/abs/1907.12225}{arXiv:1907.12225 [astro-ph.CO]}].



%\cite{Wang:2023qfm}
\bibitem{Wang:2023qfm}
Q.~Wang, X.~Ren, B.~Wang, Y.~F.~Cai, W.~Luo and E.~N.~Saridakis,
%``Galaxy{\textendash}Galaxy Lensing Data: f(T) Gravity Challenges General
%Relativity,''
Astrophys. J. \textbf{969}, no.2, 119 (2024)
[\href{https://arxiv.org/abs/2312.17053}{arXiv:2312.17053 [astro-ph.CO]}].




%\cite{Khalifeh:2019idu}
\bibitem{Khalifeh:2019idu}
A.~R.~Khalifeh and R.~Jimenez,
%``Dwarf galaxies without dark matter: constraints on modified gravity,''
Mon. Not. Roy. Astron. Soc. \textbf{501}, no.1, 254-260 (2021)
[\href{https://arxiv.org/abs/1912.08592}{arXiv:1912.08592 [gr-qc]}].

%\cite{Schmidt:2010jr}
\bibitem{Schmidt:2010jr}
F.~Schmidt,
%``Dynamical masses in modified gravity,''
Phys. Rev. D \textbf{81}, no.10, 103002 (2010)
[\href{https://arxiv.org/abs/1003.0409}{arXiv:1003.0409 [astro-ph.CO]}].


%\cite{Dantas2026}
\bibitem{Dantas2026}
C.~C.~Dantas, A.~L.~B.~Ribeiro and H.~V.~Capelato,
%``The Radial Acceleration Relation in Galaxies and Clusters from a Two-component,
%Virial-motivated Framework,''
Astrophys. J. \textbf{1008}, 58 (2026)
[\href{https://arxiv.org/abs/2607.29314}{arXiv:2607.29314 [astro-ph.GA]}].

%\cite{Milgrom:2013fva}
\bibitem{Milgrom:2013fva}
M.~Milgrom,
%``General virial theorem for modified-gravity MOND,''
Phys. Rev. D \textbf{89}, no.2, 024016 (2014)
 [\href{https://arxiv.org/abs/1311.2579}{arXiv:1311.2579 [gr-qc]}].


%\cite{Mashhoon2016}
\bibitem{Mashhoon2016}
B.~Mashhoon,
%``Virial Theorem in Nonlocal Newtonian Gravity,''
Universe \textbf{2}, no.2, 9 (2016)
[\href{https://arxiv.org/abs/1512.01193}{arXiv:1512.01193 [astro-ph.GA]}].


%\cite{Moffat:2013uaa}
\bibitem{Moffat:2013uaa}
J.~W.~Moffat and S.~Rahvar,
%``The MOG weak field approximation {\textendash} II. Observational test of
%$Chandra$
%X-ray clusters,''
Mon. Not. Roy. Astron. Soc. \textbf{441}, no.4, 3724-3732 (2014)
[\href{https://arxiv.org/abs/1309.5077}{arXiv:1309.5077 [astro-ph.CO]}].




\bibitem{Brownstein2007}
J.~R.~Brownstein and J.~W.~Moffat,
%``The Bullet Cluster 1E0657-558 evidence shows Modified Gravity in the absence of
%Dark Matter,''
Mon. Not. Roy. Astron. Soc. \textbf{382}, 29-47 (2007)
[\href{https://arxiv.org/abs/astro-ph/0702146}{arXiv:astro-ph/0702146 [astro-ph]}].




%\cite{Israel2016}
\bibitem{Israel2016}N.~S.~Israel and J.~W.~Moffat,
%``The Train Wreck Cluster Abell 520 and the Bullet Cluster 1E0657-558 in a
%Generalized Theory of Gravitation,''
Galaxies \textbf{6}, no.2, 41 (2018)
%doi:10.3390/galaxies6020041
[\href{https://arxiv.org/abs/1606.09128}{arXiv:1606.09128 [astro-ph.CO]}].



%\cite{Nieuwenhuizen2018}
\bibitem{Nieuwenhuizen2018}
T.~M.~Nieuwenhuizen, A.~Morandi and M.~Limousin,
%``Modified Gravity and its test on galaxy clusters,''
Mon. Not. Roy. Astron. Soc. \textbf{476}, no.3, 3393-3398 (2018)
[\href{https://doi.org/10.1093/mnras/sty380}{doi:10.1093/mnras/sty380}].


%\cite{Milgrom:1983ca}
\bibitem{Milgrom:1983ca}
M.~Milgrom,
%``A modification of the Newtonian dynamics as a possible alternative to the hidden
%mass hypothesis,''
Astrophys. J. \textbf{270}, 365-370 (1983)
[\href{https://doi.org/10.1086/161130}{doi:10.1086/161130}].

%\cite{McGaugh:2016leg}
\bibitem{McGaugh:2016leg}
S.~S.~McGaugh, F.~Lelli and J.~M.~Schombert,
%``Radial Acceleration Relation in Rotationally Supported Galaxies,''
Phys. Rev. Lett. \textbf{117}, no.20, 201101 (2016)
[\href{https://arxiv.org/abs/1609.05917}{arXiv:1609.05917 [astro-ph.GA]}].

%\cite{Lelli:2016cui}
\bibitem{Lelli:2016cui}
F.~Lelli, S.~S.~McGaugh, J.~M.~Schombert and M.~S.~Pawlowski,
%``One Law to Rule Them All: The Radial Acceleration Relation of Galaxies,''
Astrophys. J. \textbf{836}, no.2, 152 (2017)
[\href{https://arxiv.org/abs/1610.08981}{arXiv:1610.08981 [astro-ph.GA]}].

%\cite{Rodrigues:2018duc}
\bibitem{Rodrigues:2018duc}
D.~C.~Rodrigues, V.~Marra, A.~del Popolo and Z.~Davari,
%``Absence of a fundamental acceleration scale in galaxies,''
Nature Astron. \textbf{2}, 668-672 (2018)
[\href{https://arxiv.org/abs/1806.06803}{arXiv:1806.06803 [astro-ph.GA]}].

%\cite{Li2021}
\bibitem{Li2021}
P.~Li, F.~Lelli, S.~McGaugh, J.~Schombert and K.-H.~Chae,
%``A cautionary tale in fitting galaxy rotation curves with Bayesian techniques: does
%Newton's constant vary from galaxy to galaxy?,''
Astron. Astrophys. \textbf{646}, L13 (2021)
[\href{https://arxiv.org/abs/2101.11644}{arXiv:2101.11644 [astro-ph.GA]}].

%\cite{Chan2022}
\bibitem{Chan2022}
M.~H.~Chan, S.~Desai and A.~Del Popolo,
%``There is no universal acceleration scale in galaxies,''
Publ. Astron. Soc. Jpn. \textbf{74}, no.6, 1441-1452 (2022)
[\href{https://arxiv.org/abs/2205.07515}{arXiv:2205.07515 [astro-ph.GA]}].

%\cite{Julio2025}
\bibitem{Julio2025}
M.~P.~J\'ulio, J.~I.~Read, M.~S.~Pawlowski \textit{et al.},
%``The radial acceleration relation at the EDGE of galaxy formation: Testing its
%universality in low-mass dwarf galaxies,''
Astron. Astrophys. \textbf{704}, A330 (2025)
[\href{https://arxiv.org/abs/2510.06905}{arXiv:2510.06905 [astro-ph.GA]}].



%\cite{Ciocan2026}
\bibitem{Ciocan2026}
B.~I.~Ciocan, N.~F.~Bouch\'e, J.~Fensch \textit{et al.},
%``MUSE-DARK III: The evolution of the radial acceleration relation at intermediate
%redshifts,''
Astron. Astrophys. \textbf{709}, L16 (2026)
[\href{https://arxiv.org/abs/2604.22613}{arXiv:2604.22613 [astro-ph.GA]}].




%\cite{Kelleher2024}
\bibitem{Kelleher2024}
R.~Kelleher and F.~Lelli,
%``Galaxy clusters in Milgromian dynamics: Missing matter, hydrostatic bias, and the
%external field effect,''
Astron. Astrophys. \textbf{688}, A78 (2024)
[\href{https://arxiv.org/abs/2405.08557}{arXiv:2405.08557 [astro-ph.CO]}].



%\cite{Moffat2006}
\bibitem{Moffat2006}
J.~W.~Moffat,
%``Scalar-tensor-vector gravity theory,''
J. Cosmol. Astropart. Phys. \textbf{2006}, no.03, 004 (2006)
[\href{https://arxiv.org/abs/gr-qc/0506021}{arXiv:gr-qc/0506021 [gr-qc]}].

%\cite{Moffat2013}
\bibitem{Moffat2013}
J.~W.~Moffat and S.~Rahvar,
%``The MOG weak field approximation and observational test of galaxy rotation
%curves,''
Mon. Not. Roy. Astron. Soc. \textbf{436}, no.2, 1439-1451 (2013)
[\href{https://arxiv.org/abs/1306.6383}{arXiv:1306.6383 [astro-ph.GA]}].



%\cite{Negrelli2018}
\bibitem{Negrelli2018}
C.~Negrelli, M.~Benito, S.~Landau, F.~Iocco and L.~Kraiselburd,
%``Testing modified gravity theory in the Milky Way,''
Phys. Rev. D \textbf{98}, no.10, 104061 (2018)
[\href{https://arxiv.org/abs/1810.07200}{arXiv:1810.07200 [astro-ph.GA]}].

%\cite{DeMartino2017}
\bibitem{DeMartino2017}
I.~De Martino and M.~De Laurentis,
%``On the universality of MOG weak field approximation at galaxy cluster scale,''
Phys. Lett. B \textbf{770}, 440-444 (2017)
[\href{https://arxiv.org/abs/1705.02366}{arXiv:1705.02366 [astro-ph.CO]}].


%\cite{Mashhoon2011}
\bibitem{Mashhoon2011}
B.~Mashhoon,
%``Nonlocal Gravity,''
[\href{https://arxiv.org/abs/1101.3752}{arXiv:1101.3752 [gr-qc]}].

%\cite{Hehl2009}
\bibitem{Hehl2009}
F.~W.~Hehl and B.~Mashhoon,
%``Nonlocal Gravity Simulates Dark Matter,''
Phys. Lett. B \textbf{673}, no.5, 279-282 (2009)
[\href{https://arxiv.org/abs/0812.1059}{arXiv:0812.1059 [gr-qc]}].




%\cite{Rahvar2014}
\bibitem{Rahvar2014}
S.~Rahvar and B.~Mashhoon,
%``Observational Tests of Nonlocal Gravity: Galaxy Rotation Curves and Clusters of
%Galaxies,''
Phys. Rev. D \textbf{89}, no.10, 104011 (2014)
[\href{https://arxiv.org/abs/1401.4819}{arXiv:1401.4819 [astro-ph.GA]}].


%\cite{Chicone2012}
\bibitem{Chicone2012}
C.~Chicone and B.~Mashhoon,
%``Nonlocal Gravity: Modified Poisson's Equation,''
J. Math. Phys. \textbf{53}, no.4, 042501 (2012)
[\href{https://arxiv.org/abs/1111.4702}{arXiv:1111.4702 [gr-qc]}].




%\cite{Bardeen1973}
\bibitem{Bardeen1973}
J.~M.~Bardeen, B.~Carter and S.~W.~Hawking,
%``The four laws of black hole mechanics,''
Commun. Math. Phys. \textbf{31}, no.2, 161-170 (1973)
[\href{https://doi.org/10.1007/BF01645742}{doi:10.1007/BF01645742}].

%\cite{Bekenstein1973}
\bibitem{Bekenstein1973}
J.~D.~Bekenstein,
%``Black Holes and Entropy,''
Phys. Rev. D \textbf{7}, no.8, 2333-2346 (1973)
[\href{https://doi.org/10.1103/PhysRevD.7.2333}{doi:10.1103/PhysRevD.7.2333}].

%\cite{Hawking1975}
\bibitem{Hawking1975}
S.~W.~Hawking,
%``Particle Creation by Black Holes,''
Commun. Math. Phys. \textbf{43}, no.3, 199-220 (1975)
[\href{https://doi.org/10.1007/BF02345020}{doi:10.1007/BF02345020}].

%\cite{Jacobson1995}
\bibitem{Jacobson1995}
T.~Jacobson,
%``Thermodynamics of Spacetime: The Einstein Equation of State,''
Phys. Rev. Lett. \textbf{75}, no.7, 1260-1263 (1995)
[\href{https://arxiv.org/abs/gr-qc/9504004}{arXiv:gr-qc/9504004 [gr-qc]}].

%\cite{Padmanabhan2002}
\bibitem{Padmanabhan2002}
T.~Padmanabhan,
%``Classical and quantum thermodynamics of horizons in spherically symmetric
%spacetimes,''
Class. Quant. Grav. \textbf{19}, no.21, 5387-5408 (2002)
[\href{https://arxiv.org/abs/gr-qc/0204019}{arXiv:gr-qc/0204019 [gr-qc]}].

%\cite{Padmanabhan2005}
\bibitem{Padmanabhan2005}
T.~Padmanabhan,
%``Gravity and the thermodynamics of horizons,''
Phys. Rept. \textbf{406}, no.2, 49-125 (2005)
[\href{https://arxiv.org/abs/gr-qc/0311036}{arXiv:gr-qc/0311036 [gr-qc]}].

%\cite{Ver}
\bibitem{Ver}
E.~P.~Verlinde,
%``On the Origin of Gravity and the Laws of Newton,''
JHEP \textbf{04}, 029 (2011)
[\href{https://arxiv.org/abs/1001.0785}{arXiv:1001.0785 [hep-th]}].





%\cite{Tsallis1988}
\bibitem{Tsallis1988}
C.~Tsallis,
%``Possible generalization of Boltzmann-Gibbs statistics,''
J. Stat. Phys. \textbf{52}, no.1-2, 479-487 (1988)
[\href{https://doi.org/10.1007/BF01016429}{doi:10.1007/BF01016429}].

%\cite{TsallisCirto2013}
\bibitem{TsallisCirto2013}
C.~Tsallis and L.~J.~L.~Cirto,
%``Black hole thermodynamical entropy,''
Eur. Phys. J. C \textbf{73}, no.7, 2487 (2013)
[\href{https://doi.org/10.1140/epjc/s10052-013-2487-6}
{doi:10.1140/epjc/s10052-013-2487-6}].

%\cite{Sheykhi2020}
\bibitem{Sheykhi2020}
A.~Sheykhi,
%``New explanation for accelerated expansion and flat galactic rotation curves,''
Eur. Phys. J. C \textbf{80}, no.1, 25 (2020)
[\href{https://arxiv.org/abs/1912.08693}{arXiv:1912.08693 [physics.gen-ph]}].

%\cite{Shamari2026}
\bibitem{Shamari2026}
S.~Shamari and A.~Sheykhi,
%``Resolving Galactic and Cluster Dynamics Without Dark Matter: Tsallis Entropy as
%the Unique Foundation of Emergent Gravity,''
[\href{https://arxiv.org/abs/2607.19435}{arXiv:2607.19435 [astro-ph.GA]}].





%\cite{Tian2024}
\bibitem{Tian2024}
Y.~Tian, C.-M.~Ko, P.~Li, S.~McGaugh and S.~L.~Poblete,
%``A distinct radial acceleration relation across the brightest cluster galaxies and
%galaxy clusters,''
Astron. Astrophys. \textbf{684}, A180 (2024)
[\href{https://arxiv.org/abs/2402.12016}{arXiv:2402.12016 [astro-ph.GA]}].



%\cite{Pradyumna:2020qrx}
\bibitem{Pradyumna:2020qrx}
S.~Pradyumna, S.~Gupta, S.~Seeram and S.~Desai,
%``Yet another test of Radial Acceleration Relation for galaxy clusters,''
Phys. Dark Univ. \textbf{31}, 100765 (2021)
%doi:10.1016/j.dark.2020.100765
[\href{https://arxiv.org/abs/2011.06421}{arXiv:2011.06421 [astro-ph.CO]}].





%\cite{Li2023}
\bibitem{Li2023}
P.~Li, Y.~Tian, M.~P.~J\'ulio \textit{et al.},
%``Measuring galaxy cluster mass profiles into the low-acceleration regime with
%galaxy kinematics,''
Astron. Astrophys. \textbf{677}, A24 (2023)
[\href{https://arxiv.org/abs/2303.10175}{arXiv:2303.10175 [astro-ph.CO]}].










%\cite{Mistele2025}
\bibitem{Mistele2025}
T.~Mistele, F.~Lelli, S.~McGaugh, J.~Schombert and B.~Famaey,
%``Mass models of galaxy clusters from a non-parametric weak-lensing
%reconstruction,''
Open J. Astrophys. \textbf{8}, 132 (2025)
[\href{https://arxiv.org/abs/2506.13716}{arXiv:2506.13716 [astro-ph.CO]}].






%\cite{Sollima2012}
\bibitem{Sollima2012}
A.~Sollima, M.~Bellazzini and J.-W.~Lee,
%``A Comparison between the Stellar and Dynamical Masses of Six Globular Clusters,''
Astrophys. J. \textbf{755}, no.2, 156 (2012)
[\href{https://arxiv.org/abs/1206.4828}{arXiv:1206.4828 [astro-ph.GA]}].


%\cite{Wolf:2009tu}
\bibitem{Wolf:2009tu}
J.~Wolf, G.~D.~Martinez, J.~S.~Bullock, M.~Kaplinghat, M.~Geha, R.~R.~Munoz,
J.~D.~Simon and F.~F.~Avedo,
%``Accurate Masses for Dispersion-supported Galaxies,''
Mon. Not. Roy. Astron. Soc. \textbf{406}, 1220 (2010)
[\href{https://arxiv.org/abs/0908.2995}{arXiv:0908.2995
[astro-ph.CO]}].



\bibitem{Chowdhury2019}
A. Chowdhury,
%“A dearth of atomic hydrogen in NGC 1052-DF2,”
Mon. Not. R. Astron. Soc. Lett. 482, L99–L101 (2019).
%doi:10.1093/mnrasl/sly192


\bibitem{PrugnielSimien1997}
P.~Prugniel and F.~Simien,
%``The fundamental plane of early-type galaxies: non-homology of the spatial
%structure,''
Astron. Astrophys. \textbf{321}, 111-122 (1997).

%\cite{Neto:1999gx}
\bibitem{Neto:1999gx}
G.~B.~Lima Neto, D.~Gerbal and I.~Marquez,
%``The specific entropy of elliptical galaxies: an explanation for profile shape
%distance indicators?,''
Mon. Not. Roy. Astron. Soc. \textbf{309}, 481 (1999)
%doi:10.1046/j.1365-8711.1999.02849.x
[\href{https://arxiv.org/abs/astro-ph/9905048}{arXiv:astro-ph/9905048 [astro-ph]}].


%\cite{Moffat:2007nj}
\bibitem{Moffat:2007nj}
J.~W.~Moffat and V.~T.~Toth,
%``Fundamental parameter-free solutions in modified gravity,''
Class. Quant. Grav. \textbf{26}, 085002 (2009)
%doi:10.1088/0264-9381/26/8/085002
[\href{https://arxiv.org/abs/0712.1796}{arXiv:0712.1796
[gr-qc]}].







%\cite{Roshan2022}
\bibitem{Roshan2022}
M.~Roshan and B.~Mashhoon,
%``Characteristics of Effective Dark Matter in Nonlocal Gravity,''
Astrophys. J. \textbf{934}, no.1, 9 (2022)
[\href{https://arxiv.org/abs/2201.12852}{arXiv:2201.12852 [astro-ph.GA]}].



%\cite{Ghirardini:2018byi}
\bibitem{Ghirardini:2018byi}
V.~Ghirardini, D.~Eckert, S.~Ettori, E.~Pointecouteau, S.~Molendi, M.~Gaspari,
M.~Rossetti, S.~De Grandi, M.~Roncarelli and H.~Bourdin, \textit{et al.},
%``Universal thermodynamic properties of the intracluster medium over two decades in
%radius in the X-COP sample,''
Astron. Astrophys. \textbf{621}, A41 (2019)
[\href{https://arxiv.org/abs/1805.00042}{arXiv:1805.00042 [astro-ph.CO]}].




%\cite{Ettori:2018tus}
\bibitem{Ettori:2018tus}
S.~Ettori, V.~Ghirardini, D.~Eckert, E.~Pointecouteau, F.~Gastaldello, M.~Sereno,
M.~Gaspari, S.~Ghizzardi, M.~Roncarelli and M.~Rossetti,
%``Hydrostatic mass profiles in X-COP galaxy clusters,''
Astron. Astrophys. \textbf{621}, A39 (2019)
[\href{https://arxiv.org/abs/1805.0003}{arXiv:1805.00035 [astro-ph.CO]}].




%\cite{Eckert:2018mlz}
\bibitem{Eckert:2018mlz}
D.~Eckert, V.~Ghirardini, S.~Ettori, E.~Rasia, V.~Biffi, E.~Pointecouteau,
M.~Rossetti, S.~Molendi, F.~Vazza and F.~Gastaldello, \textit{et al.},
%``Non-thermal pressure support in X-COP galaxy clusters,''
Astron. Astrophys. \textbf{621}, A40 (2019)
%doi:10.1051/0004-6361/201833324
[\href{https://arxiv.org/abs/1805.00034}{arXiv:1805.00034 [astro-ph.CO]}].




%\cite{Vikhlinin:2005mp}
\bibitem{Vikhlinin:2005mp}
A.~Vikhlinin, A.~Kravtsov, W.~Forman, C.~Jones, M.~Markevitch, S.~S.~Murray and
L.~Van Speybroeck,
%``Chandra sample of nearby relaxed galaxy clusters: Mass, gas fraction, and
%mass-temperature relation,''
Astrophys. J. \textbf{640}, 691-709 (2006)
 [\href{https://arxiv.org/abs/astro-ph/0507092}{arXiv:astro-ph/0507092 [astro-ph]}].





%\cite{Ettori:2021bug}
\bibitem{Ettori:2021bug}
S.~Ettori and D.~Eckert,
%``Tracing the non-thermal pressure and hydrostatic bias in galaxy clusters,''
Astron. Astrophys. \textbf{657}, L1 (2022)
[\href{https://arxiv.org/abs/2112.07554}{arXiv:2112.07554 [astro-ph.CO]}].











 \end{thebibliography}
\end{document}